\documentclass[aps,prx,reprint,superscriptaddress,floatfix,
longbibliography]{revtex4-2}
\usepackage{amsmath,amssymb,amsfonts,mathtools}
\usepackage{graphicx}
\usepackage{xcolor}
\usepackage[colorlinks=true,allcolors=blue]{hyperref}
\usepackage[T1]{fontenc}
\usepackage{lmodern}
\usepackage{bm}
\usepackage[normalem]{ulem}
\usepackage{booktabs}
\usepackage{multirow}
\usepackage{slashed}
\usepackage{ragged2e}
\usepackage{comment}
\usepackage{xspace}
\usepackage{mathrsfs}
\usepackage{orcidlink}
\usepackage{listings}
\usepackage{tikz}
\usepackage{subcaption}
\usepackage{ragged2e}
\usetikzlibrary{arrows,arrows.meta}
\usepackage[braket,qm]{qcircuit}
\usepackage[normalem]{ulem}
\usepackage[utf8]{inputenc}
\usepackage{float}
\usepackage{subcaption}

\makeatletter
\renewcommand{\onecolumngrid}{%
  \do@columngrid{one}{\@ne}%
  \let\set@footnotewidth\set@footnotewidth@one
  \let\compose@footnotes\compose@footnotes@one
}
\makeatother

\definecolor{forestgreen}{rgb}{0.13, 0.55, 0.13}

\definecolor{green}{RGB}{34,139,34}

\begin{document}

\title{Open collective light–matter and phonon interactions \\
on hybrid CV-DV quantum simulator}

\author{Jaber~I.~Taher\orcidlink{0009-0003-0189-4317}}
\email{mtaher@ncsu.edu}
\affiliation{Department of Physics and Astronomy, North Carolina State University, Raleigh, North Carolina 27695, USA}

\author{Muhammad Asaduzzaman\orcidlink{0000-0001-7559-3873}}
\email{masaduz@ncsu.edu}
\affiliation{Department of Physics and Astronomy, North Carolina State University, Raleigh, North Carolina 27695, USA}

\author{Isaac Svedberg\orcidlink{0009-0004-5495-7075}}
\email{svedbergisaac@gmail.com}
\affiliation{Department of Physics and Astronomy, North Carolina State University, Raleigh, North Carolina 27695, USA}

\author{Alexander~F.~Kemper\orcidlink{0000-0002-5426-5181}}
\email{akemper@ncsu.edu}
\affiliation{Department of Physics and Astronomy, North Carolina State University, Raleigh, North Carolina 27695, USA}

\begin{abstract}
Collective light--matter interactions can give rise to extraordinary many-body phenomena, such as superfluorescence. However, simulating their open-system dynamics classically becomes increasingly challenging as the Hilbert-space dimension grows exponentially with the number of emitters. A hybrid continuous-variable--discrete-variable (CV--DV) quantum architecture, in which photons and phonons are encoded in bosonic modes and emitters in qubits, offers a native platform for light-matter interactions. Gate-level circuits are developed for collective emitters coupled to single-mode and multimode environments, with dissipation implemented through a reset-ancilla collision model and with position-dependent couplings. Starting from the Wigner--Weisskopf model, a hierarchy of increasingly realistic models is used to approach free-space collective emission. A finite set of closed modes reproduces the superfluorescent burst but exhibits recurrences. Introducing a lossy mode removes these recurrences, while several damped directional modes capture the reduction in collective emission as the spatial extent of the ensemble increases. Applied to exciton–phonon–photon interactions in lead-halide perovskites, the full quantum simulation reveals exciton–lattice correlations that persist long after the emission burst and are absent in mean-field treatments, and shows how linear and quadratic exciton--phonon couplings enhance or suppress superfluorescence. The results highlight the potential of hybrid architectures for simulating correlated light--matter dynamics.
\end{abstract}

\maketitle

\section{Introduction} 
Superfluorescence (SF) is the cooperative emission of an initially inverted ensemble of two-level systems (TLSs). Correlations between the emitters build up spontaneously, and the ensemble releases its energy in a delayed, intense burst rather than as independent emitters~\cite{dicke1954coherence, rehler1971superradiance, gross1982superradiance}. As first predicted by Dicke~\cite{dicke1954coherence}, when the emitters are confined within a region much smaller than the emission wavelength, the electromagnetic field can no longer distinguish them; they couple to the same radiation mode and behave as a single collective dipole. Following the first observation of SF in a dilute gas~\cite{skribanowitz1973observation}, the theory of this process was developed by Bonifacio and Lugiato~\cite{bonifacio1975cooperative} and placed in the broader context of collective spontaneous emission by Gross and Haroche~\cite{gross1982superradiance}. In solid-state systems, dephasing was expected to make the build-up of SF correlations especially difficult at elevated temperatures. Nevertheless, SF has been observed in lead-halide perovskite nanocrystal superlattices, hybrid perovskite thin films, and other solid-state systems, in some cases even at room temperature~\cite{raino2018superfluorescence,findik2021high,biliroglu2022room,biliroglu2025unconventional,aggarwal2025room,huang2022room}. Biliroglu \textit{et al.} attributed this robustness in perovskites to the lattice~\cite{biliroglu2022room, biliroglu2025unconventional}: each exciton carries a local lattice distortion (a polaron), and above a critical density these distortions oscillate in phase and merge into a single extended distortion shared by all excitons. The excitons and this distortion sustain each other through the exciton--lattice coupling, which is why the state is called solitonic, and the excitons in it are shielded from thermal dephasing. These room-temperature observations have renewed interest in the mechanisms that sustain cooperative emission in realistic materials. Recent Dicke-model studies provide a broader theoretical context for such collective light--matter dynamics~\cite{fuchs2021superradiance,malz2022largen,rosario2025unraveling,sierra2022dimensionality}.

To investigate SF and its proposed exciton--lattice interaction mechanism in the presence of radiation, we seek a description in which the emitters, radiation field, and lattice are all quantum degrees of freedom. Simulating this coupled system from first principles poses several challenges. First, free space contains a continuum of electromagnetic modes, and the collective rate depends on the ensemble geometry through the mode phases, which a single running-wave mode cannot represent. An exact description would therefore require an infinite-dimensional Hilbert space, and even a finite approximation quickly becomes prohibitive as the numbers of modes and TLSs grow. Second, free space is an open system, in which emitted photons propagate away and never return, so the emission is irreversible. A finite Hilbert space describes a closed system, which cannot capture this irreversibility on its own, so an open-system description is needed rather than closed Hamiltonian dynamics. Third, in perovskites the excitons are coupled both to the continuum of photon modes, so the first two difficulties apply, and to a large number of lattice phonon modes. Here, the lattice itself is quantum, and the quantity of interest, the correlation between the excitons and the lattice displacement, is set to zero by
construction in a mean-field treatment.

For $N_{\mathrm{TLS}}$ emitters and $N_q$ bosonic modes truncated at $N_{\rm trunc}$ Fock levels, the Hilbert-space dimension is $2^{N_{\mathrm{TLS}}}N_{\rm trunc}^{N_q}$, squared for a density matrix; the perovskite simulations require large Fock-level truncation for a single rocking mode at zero temperature, and thermal phonon occupation at experimentally relevant temperatures raises this further. The finite-temperature regime in which the experiments operate therefore requires a large Fock space truncation, which is difficult to reach in classical simulation and becomes intractable as the system size grows.

The rapid increase in Hilbert space dimension needed to represent a large number of bosonic modes indicates that it would be beneficial to simulate the problem using hardware that inherently supports bosonic degrees of freedom. The building block for quantum simulation of such systems: two-level systems coupled to bosonic modes, is the native layout of hybrid continuous-variable--discrete-variable (CV--DV) quantum processors, in which qubits and bosonic modes are coupled to each other~\cite{liu2026hybrid, crane2026hybrid, kemper2025hybrid}. Each bosonic mode is represented directly by an oscillator: an emitter maps onto a qubit and a photon or phonon mode onto a qumode, and the light--matter exchange and the linear and quadratic exciton--phonon couplings decompose into standard CV--DV gates. Because couplings, geometry, and dissipation rates are circuit parameters, such a processor can also scan regimes that would require different materials or samples in experiment.

The advantage over qubit-only hardware lies in how the bosonic modes are represented in the CV--DV simulators. Qubit-only implementations of many-emitter models, including the Wigner--Weisskopf model~\cite{vincent2026dynamics}, must encode every bosonic mode in qubits, and this binary encoding adds a gate overhead for every mode. CV--DV processors avoid this encoding, and CV--DV simulations have recently been applied to spin--boson and vibronic models~\cite{leppakangas2025quantum, vu2025computational}, to ground-state and critical properties of Dicke-type models~\cite{shapiro2025digital, aravind2026simulating}, and to lattice gauge theories~\cite{crane2026hybrid, saner2026aharonov, ale2025quantum, ale2026simulating, ale2026encoding}. To our knowledge, a gate-level CV--DV construction for open collective emission that includes both the spatial extent of the ensemble and a lattice whose vibrational modes are treated quantum mechanically, with the dissipative channels built into the circuit rather than imposed by a classical master-equation solver, has not been reported. This paper provides that construction.

In this work, we build a hierarchy of gate-level circuit models for collective emission: a closed Wigner--Weisskopf model with a finite set of modes, a single lossy mode, position-dependent couplings in a cavity standing wave, several damped directional modes, and phonon-modified collective emission of photons. Each added physical ingredient enters as one circuit primitive, and each dissipative channel is implemented by one reset ancilla. We validate the reset-ancilla collision model against the exact Dicke-ladder solution for up to eight emitters. Compared with a qubit-only encoding of each mode in $q$ qubits, the CV--DV circuit reduces the number of entangling gates per emitter--mode exchange term by a factor of $\mathcal{O}(q^2 2^q)$.

From noiseless classical emulations of these circuits, we find that position-dependent couplings in a single cavity mode weaken the superfluorescent burst of $N_{\mathrm{TLS}}=8$ emitters without destroying it, because the emitters still share a single collective decay channel, and that part of the excitation is trapped in dark states. Several damped directional modes make the burst depend on the spatial extent of the ensemble and give a weakly directional emission pattern. Applied to exciton--phonon--photon interactions in perovskites, the full quantum treatment of the lattice reveals exciton--lattice correlations that build up during the burst and are absent in mean-field treatments, which replace the lattice displacement by a classical field~\cite{biliroglu2025unconventional}, and a map in the plane of the linear and quadratic exciton--phonon couplings shows that superfluorescence weakens rapidly with increasing quadratic coupling.

The manuscript is organized as follows. Section~\ref{sec:Wigner-Weisskopf} studies collective emission with a finite set of closed modes and compares the cost of CV--DV and qubit-only encodings. Section~\ref{sec:Open_Dicke} introduces dissipation, first through a single lossy mode (Section~\ref{subsec:single_mode}), then through position-dependent couplings (Section~\ref{subsec:nonuniform_WW}) and several damped directional modes (Section~\ref{subsec:multi_mode_Dicke}). Section~\ref{sec:Phonon_ind_SF} applies the framework to exciton--phonon--photon superfluorescence in perovskites, and Section~\ref{sec:Conclusion} summarizes the results and discusses future directions.

\section{Collective emission with finite modes}
\label{sec:Wigner-Weisskopf}

In this section, we investigate whether a closed light--matter system with the emitters encoded in qubits and a radiation bath approximated with a finite set of qumodes can capture the collective emission of an initially inverted emitter ensemble in free space. We also study how the spatial extent of the ensemble affects the emission. The emitted excitation shows recurrence, so the dynamics of the free-space emission can be modeled only up to this recurrence time, which motivates the lossy modes in the next section. 
We discuss simulation on the hybrid CV--DV quantum processor, and
estimate the gate cost of these simulations on CV--DV hardware and compare it with a qubit-only encoding of the modes.

\subsection{Model description}
We begin with the Wigner--Weisskopf Hamiltonian~\cite{weisskopf1930berechnung}, which provides the standard microscopic description of spontaneous emission from an ensemble of $N_\text{TLS}$ TLSs coupled to the quantized electromagnetic field,
\begin{align}
    H = H_{\rm TLS} + H_{\rm field} + H_{\rm int},
\end{align}
where $H_{\rm TLS}$ is the free energy of the TLS ensemble, $H_{\rm field}$ is the free electromagnetic field, and $H_{\rm int}$ describes the exchange of excitations between the TLSs and the various field modes under the rotating-wave approximation (RWA),
\begin{align}
H_{\rm int}
=
\sum_{j}\sum_{\bm{k},\lambda}
\left(
g_{j\bm{k}\lambda}\,
\sigma_j^+
a_{\bm{k}\lambda}
+
g_{j\bm{k}\lambda}^*\,
\sigma_j^-
a_{\bm{k}\lambda}^\dagger
\right),
\end{align}
where $a_{\bm{k}\lambda}^\dagger$ ($a_{\bm{k}\lambda}$) creates (annihilates) a photon in mode $(\bm{k},\lambda)$, with $\lambda$ labeling the two transverse polarizations, and $\sigma_j^\pm$ are the raising and lowering operators of the $j$th TLS.

In general, the coupling coefficient
\begin{align}
g_{j\bm{k}\lambda} \propto \hat{\bm{e}}_\lambda(\bm{k})\cdot \bm{d}_j\, u_{\bm{k}}(\bm{r}_j)
\end{align}
depends on the transition dipole moment $\bm{d}_j$ of the $j$th emitter, its orientation relative to the mode polarization $\hat{\bm{e}}_\lambda(\bm{k})$, and the spatial mode profile $u_{\bm{k}}(\bm{r}_j)$ at the emitter's location. We simplify this by assuming that every TLS has the same transition dipole moment (equal magnitude and orientation), so that the coupling amplitude is emitter-independent, and we retain only the spatial dependence coming from the plane-wave mode profile. This gives
$g_{j\bm{k}\lambda}=g_{\bm{k}\lambda}\,e^{i\bm{k}\cdot\bm{r}_j}$,
where $g_{\bm{k}\lambda}$ is independent of the emitter index and $\bm{r}_j$ denotes the position of the $j$\textsuperscript{th} TLS. The exponential phase factor accounts for the propagation of the electromagnetic field between different emitters, so that emitters located at different positions acquire different coupling phases even though they interact with the field with equal strength.

\begin{figure*}[htbp]
  \centering
  \includegraphics{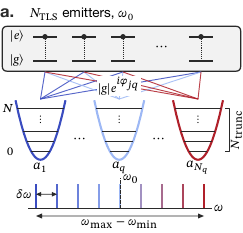}\hfill
  \includegraphics{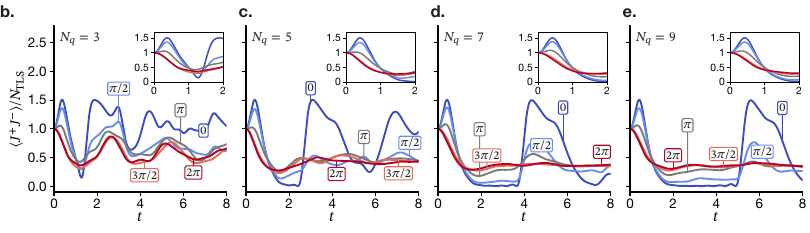}
  \caption{\justifying
    \textbf{Exploring collective phenomena of light-matter physics with CV/DV simulator.} \textbf{a.} The simulated model: $N_{\rm TLS}$ emitters, initially all excited, coupled to $N_q$ equally spaced modes through $|g|\,e^{i\varphi_{jq}}$ with $\varphi_{jq}\in[-s/2,s/2]$, in a closed system. \textbf{b.}--\textbf{e.} $\langle J^+J^-\rangle/N_{\rm TLS}$ for a single random set $\varphi_{jq}$ with $N_{\rm TLS}=6$, using Fock truncation $N_{\rm trunc}=N_{\rm TLS}+1$, and $N_q$ modes with spacing $\delta\omega$ spanning $\omega_{\rm max}-\omega_{\rm min}=10$, with the central mode on resonance. The coupling $|g|=\sqrt{\gamma\,\delta\omega/2\pi}$ keeps $\gamma\approx0.84$ fixed. Curves are labeled by $s$ for one random phase pattern. Insets show $0\le t\le2$. 
   On the hybrid processor, phase disorder of strength $s$ enters only through the phases of the JC interactions. }
  \label{fig:phase_spread}
\end{figure*}

For modes propagating in different directions, the relative phase $\Delta\phi_{ij}=\bm{k}\cdot(\bm{r}_i-\bm{r}_j)$ differs from mode to mode. Rather than fixing a geometry, we model this mode-dependent phase disorder by drawing $\varphi_{jq}$ independently and uniformly from $[-s/2,s/2]$ for each emitter--mode pair, using a single random pattern scaled by $s$. The spread $s$ thus sets the strength of the phase disorder: $s=0$ corresponds to co-located emitters, while larger $s$ qualitatively mimics a spatially extended ensemble, without corresponding to a specific inter-emitter distance.

Free space provides a continuum of electromagnetic field modes, which we approximate by a finite set of modes around the emitter frequency. In the simulations, the field is represented by $N_q$ discrete modes, labeled by $q$, each with a single polarization and with equally spaced frequencies centered on the emitter frequency $\omega_0$. All couplings have the same magnitude, $g_{jq}=|g|\,e^{i\varphi_{jq}}$, with $|g|=g=\sqrt{\gamma\,\delta\omega/2\pi}$, where $\gamma$ is the golden-rule emission rate of a single emitter; for few modes, $\gamma$ only sets $|g|$ and need not be the observed decay rate. The simulated Hamiltonian is therefore
\begin{align}
\begin{split}
H_{\rm sim}={}&\sum_{j=1}^{N_{TLS}}\frac{\omega_0}{2}\sigma_j^z+\sum_{q=1}^{N_q}\omega_q\,a_q^\dagger a_q\\
&+g\sum_{j=1}^{N_{TLS}}\sum_{q=1}^{N_q}\left(e^{i\varphi_{jq}}\sigma_j^+a_q+e^{-i\varphi_{jq}}\sigma_j^-a_q^\dagger\right).
\end{split}
\label{eq:H_sim}
\end{align}
Because $H_{\rm sim}$ conserves the total number of excitations, only the detunings $\omega_q-\omega_0$ enter the dynamics, and for the fully inverted initial state $|e\cdots e\rangle\otimes|0\cdots0\rangle$ a Fock cutoff of $N_{\mathrm{TLS}}+1$ levels per mode is exact. The dynamics are obtained by classical state-vector simulation of the first-order Trotterized evolution with time step $\delta t=0.01$. To characterize the collective behavior of the ensemble, we monitor the time evolution of the collective spin correlation function
\begin{align}
C(t)
=
\left\langle
J^+(t)J^-(t)
\right\rangle,
\end{align}
where, $J^\pm=\sum_{j=1}^{N}\sigma_j^\pm$ are the collective raising and lowering operators. $C(t)$ contains the excitation of the emitters and their pairwise correlations with the uniform phases. At $s=0$, every mode couples to the emitters through $J^\pm$ alone and the emitters remain in the symmetric subspace. For $s\neq0$, mode $q$ couples instead to $J_q^-=\sum_j e^{-i\varphi_{jq}}\sigma_j^-$, which differs from mode to mode, and $C(t)$ then measures the correlations with respect to uniform phases rather than those seen by a particular mode. The qubit-based encoding of the Wigner-Weisskopf model has been studied in~\cite{vincent2026dynamics}, where the bosonic modes are also mapped onto qubits and the resulting circuits are used to follow the ensemble dynamics in various physical settings to observe superradiant emission.

\subsection{Results}
We show the evolution of the collective spin correlation $C(t)$ from the fully inverted state of $N_{\rm TLS}=6$ emitters, with the phases of the couplings $g_{jq}=|g|e^{i\varphi_{jq}}$ drawn uniformly from $[-s/2,s/2]$ in Figure~\ref{fig:phase_spread}. At $s=0$, all emitters couple with identical phases, and $C(t)$ rises above its initial value in a short collective-correlation burst with approximately the same peak height for the mode numbers shown. For the single phase pattern plotted, increasing $s$ reduces this burst, indicating weaker correlations in the uniform-phase collective operator $J^-$. The dependence of the burst on $N_{\rm TLS}$ and its comparison with the Dicke rate equations are shown in Appendix~\ref{app:WW_more}.

After the burst, the behavior is controlled by the number of modes. With few modes, the burst merges into continued exchange between the emitters and the field. With more modes and (nearly) identical phases, the correlator drops to a small value after the burst: since the emitters remain in the symmetric subspace, the excitation then resides almost entirely in the photon modes, which, each oscillating at its own frequency, drift out of phase. The excitation returns near $\tau = 2\pi/\delta\omega$, when each mode has advanced by a whole number of cycles relative to the others, consistent with the equally spaced modes coming back into phase. The return time $\tau$ grows with the number of modes $N_q$ in fixed bandwidth $B=\omega_{\rm max} -\omega_{\rm min} $, and the emission becomes irreversible only in the continuum limit where frequency spacing is zero. Increasing the phase spread $s$ suppresses both the burst and the return.

\subsection{Hybrid CV/DV and DV-only resource comparison}
\label{sec:CV_DV_cost}

Hybrid CV/DV quantum simulators present a resource advantage for bosonic Hamiltonians over qubit-only architectures. In the light-matter-phonon systems that we considered in this study, the advantage of CV/DV simulator is prominent. As we increase the number of emitters, we need to increase both the Fock-level truncation and the number of modes to accurately capture the free-space dynamics and push the recurrence time away from the peak.  This advantage arises from bypassing explicit boson-to-qubit encodings and directly implementing native spin–boson and boson–boson interactions~\cite{liu2026hybrid, crane2026hybrid, sawaya2020resource}. Note that this can introduce non-local operations in qubit devices, which are costlier due to SWAP operations required for mapping in transmon devices~\cite{zulehner2018efficient}, whereas in trapped ion devices moving atoms to entangle requires additional time, making the process slow and competing with coherence times~\cite{kielpinski2002architecture, pino2021demonstration, moses2023race}. Provided operation fidelities, gate durations, and coherence times are comparable, reduced circuit complexity can lead to enhanced simulation fidelities and enable exploration of larger bosonic Hilbert spaces. Nonetheless, the extent of this advantage is contingent upon available native interactions, the bosonic occupation cutoff, and the simulation task being targeted. 

In this example, qubit encoding becomes costly in the entangling operation for the interaction term. For single qumode rotation, no additional entangling gate is required as the operation involves only diagonal term linear in occupation number. In the CV/DV settings, interaction term between each pair of qubit and qumode requires one Jaynes--Cummings gate as we used rotating wave approximation. On the other hand, the number of entangling gates required for the qubit-only simulation depends on the Fock level truncation $N_{\rm trunc}$ or equivalently number of qubits per qumode $q=\lceil \log_2 N_{\rm trunc} \rceil$ and with the binary encoding of Reference~\cite{vincent2026dynamics} its cost is $q(3q+1)2^{q-1}$ with the generic ladder construction of each Pauli string rotation operations, where each Pauli string with weight $w$ requires $2(w-1)$ CNOT gates \cite{nielsen2010quantum}; the derivation is given in Appendix~\ref{app:cnot-count}. For the $N_{\rm TLS}=6$ simulations in Figure~\ref{fig:phase_spread}, $N_{\rm trunc}=7$ and $q=3$, giving 120 CNOT gates per emitter--mode interaction, compared with one native Jaynes--Cummings gate in the hybrid representation. For comparison, $q=2$ gives 28 CNOT gates. However, with a different encoding scheme, for example Holstein--Primakoff encoding, can reduce the entangling gate count significantly at the expense of using ancilla qubits \cite{yip2026digital}. We also have not compared gate counts of our model with other encoding schemes: binary quadrature encoding \cite{lu2026efficient}, binary or unary encoding \cite{sawaya2020resource, vincent2026dynamics}, that exist to map a Fock-level truncated bosonic mode in qubits in the literature.

In our discussion above we assume that the Jaynes--Cummings interaction is native to the hybrid processor. This holds for trapped ions in the Lamb--Dicke regime, where strongly confined ions can be coupled to motional mode with suitable electromagnetic fields to generate Jaynes--Cummings interaction as the first red sideband~\cite{leibfried2003quantum}. It is also native in atomic cavity QED, where Rydberg atoms crossing a microwave cavity follow the Jaynes--Cummings Hamiltonian~\cite{raimond2001manipulating}. In circuit QED, a Jaynes--Cummings interaction is obtained by tuning a frequency-tunable qubit into resonance with the resonator~\cite{hofheinz2008generation, hofheinz2009synthesizing}, or by a parametric red-sideband drive~\cite{beaudoin2012first, strand2013first, zeytinoglu2015microwave}.
In dispersively coupled circuit-QED processors, however, the native interaction is $\sigma_z a^\dagger a$, and universal control uses echoed conditional displacements with qubit rotations (ECD+R)~\cite{eickbusch2022fast} or SNAP gates with displacements~\cite{krastanov2015universal}; there each JC gate must itself be compiled, with a depth that depends on Fock-level truncation $N_{\rm trunc}$ and the target fidelity. On such platforms, the advantage is reduced by this compilation overhead, which is not quantified in this study.

\section{Open Wigner-Weisskopf Model in Hybrid Quantum Computer}
\label{sec:Open_Dicke}
In this section we make the bosonic modes lossy, so that emitted photons leave the system irreversibly and this suppresses the recurrences of Section~\ref{sec:Wigner-Weisskopf}. On the hybrid processor, each loss channel is implemented by an ancilla qubit coupled to the lossy mode through a Jaynes--Cummings gate and then resetting the ancilla. In Section~\ref{subsec:single_mode} we use a single lossy cavity mode with uniform couplings; in the bad-cavity limit it reproduces the collective decay of a point-like ensemble in free space, which we benchmark against the exact Dicke-ladder solution. In Section~\ref{subsec:nonuniform_WW} the emitters sit at different positions in the cavity standing wave, so their couplings differ, and we examine how superfluorescence depends on this position disorder. In Section~\ref{subsec:multi_mode_Dicke} the single cavity mode is replaced by three damped modes propagating in different directions. This extension captures the spatial extent of the ensemble and provides access to the far-field emission pattern.

\subsection{Single Mode Case with Open Dynamics}
\label{subsec:single_mode}
In the previous section, the dynamics were described by the Wigner--Weisskopf Hamiltonian and its limiting cases within the RWA. Here, we turn to the more conventional and widely studied Dicke model~\cite{dicke1954coherence, kirton2019introduction,gelhausen2017manybody}, a system of significant interest in the context of quantum simulation \cite{stroeks2026encoding,babu2026simulating}. The Dicke model follows from the Wigner--Weisskopf Hamiltonian by keeping a single mode and giving all emitters the same coupling, which corresponds to a point-like ensemble. The corresponding Hamiltonian is
\begin{align}
H_{\mathrm{Dicke}}=\omega_c a^\dagger a+\frac{\omega_0}{2} \sum_{i=1}^{N_{\mathrm{TLS}}} \sigma_i^z+g \sum_{i=1}^{N_{\mathrm{TLS}}}(\sigma_i^++ \sigma_i^-)(a + a^\dagger).
\end{align}
Under the rotating-wave approximation (RWA), we obtain
\begin{align}
H_{\mathrm{Dicke,\,RWA}}&=\omega_c a^\dagger a+\frac{\omega_0}{2} \sum_{i=1}^{N_{\mathrm{TLS}}} \sigma_i^z \nonumber \\
&+g \sum_{i=1}^{N_{\mathrm{TLS}}}(\sigma_i^+a+ \sigma_i^-a^\dagger).
\label{eq:dicke_rwa}
\end{align}

Here, we study the Dicke model (Equation~(\ref{eq:dicke_rwa})) with all TLSs initially inverted and the cavity in the vacuum state. Our aim is to reproduce the collective emission of a point-like ensemble in free space. In a closed single-mode system, energy is exchanged periodically between the TLSs and the mode, producing recurrences. In free space, by contrast, emitted photons propagate away and never return to the ensemble.

To include this irreversibility, we place the TLSs in a lossy cavity with photon decay rate $\kappa$. We write the master equation of the model
\begin{align}
\frac{d\rho}{dt}
&= -i[H_{\mathrm{Dicke,RWA}},\rho]
+\mathcal{D}[O]\rho,
\end{align}
with the cavity decay channel defined as
\begin{align}
O=\sqrt{\kappa}\, a .
\end{align}
where $\mathcal{D}[O]\rho=O\rho O^\dagger-\tfrac12\{O^\dagger O,\rho\}$.

\begin{figure}
  \centering
  \begin{tikzpicture}
    \node[inner sep=0pt] (p) {\includegraphics[width=\columnwidth,trim={0 27bp 0 0},clip]{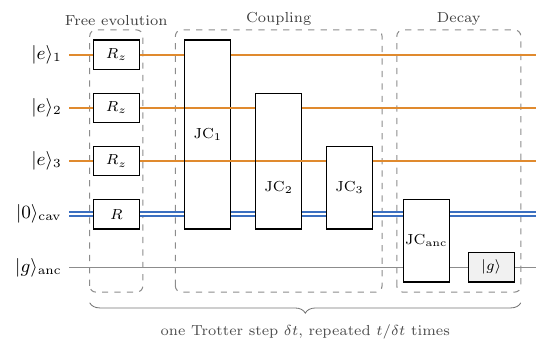}};
    \node[anchor=south west, inner sep=0pt, yshift=5pt, font=\bfseries] at (p.north west) {a.};
  \end{tikzpicture}\\[6pt]
  \begin{tikzpicture}
    \node[inner sep=0pt] (p) {\includegraphics[width=\linewidth]{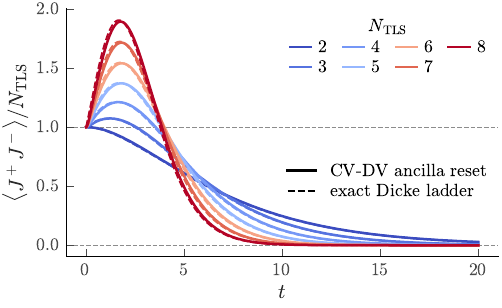}};
    \node[anchor=south west, inner sep=0pt, yshift=5pt, font=\bfseries] at (p.north west) {b.};
  \end{tikzpicture}
  \caption{\justifying\textbf{Single-mode open dynamics (RWA).}
  \textbf{a.}~Circuit for one Trotter step: free evolution, Jaynes--Cummings gates between each emitter and the electromagnetic mode, and a Jaynes--Cummings gate between the electromagnetic mode and an ancilla to implement dissipation. The ancilla is then reset and reused in the next step.
  \textbf{b.}~ Modeling free-space superradiance: normalized collective emission intensity, $\langle J^+J^-\rangle/N_{\mathrm{TLS}}$, as a function of time for $N_{\mathrm{TLS}}=2$–$8$ initially excited emitters. Solid and dashed lines show the ancilla-reset simulation and exact Dicke-ladder solution, respectively. Parameters are $\kappa=27$, $\delta t=0.001$, $g=0.96$, and $\omega_0=\omega_c$. }
  \label{fig:single_open_dicke}
\end{figure}

In the bad cavity limit $\kappa \gg 2g\sqrt{N_{\mathrm{TLS}}}$, the cavity mode can be adiabatically eliminated to an effective description of the emitters in terms of a collective dissipator, $\Gamma_{\mathrm{eff}}\mathcal{D}[J^-]$, with $\Gamma_{\mathrm{eff}}=4g^2/\kappa$~\cite{reiter2012effective}. Here $J^-=\sum_i\sigma_i^-$ is the collective lowering operator. This has the same form as the free-space master equation for an ensemble confined to a region much smaller than the emission wavelength~\cite{gross1982superradiance}. Consequently, the lossy cavity reproduces the collective temporal dynamics of free-space superradiance, including the emission burst and the evolution of the collective correlation $\langle J^+J^-\rangle(t)$.

To model the cavity decay on a hybrid quantum computer, we employ a collision-model \cite{ciccarello2022quantum, pragati2020optimal, del2020driven, rost2025long, getelina2026large, erbanni2023simulating, wang2026simulating, cattaneo2021collision} description of the environment: an ancillary qubit interacts briefly with the cavity mode with an effective interaction and is then reset afterwards, labeled as `decay' circuit block in the Figure~\ref{fig:single_open_dicke} a. Since each collision starts from an uncorrelated (reset) ancilla, this construction presents a memoryless Markovian system by design. The interaction between the cavity field and the ancillary qubit is described by a Jaynes--Cummings interaction,
\begin{align}
    g_{\rm anc}\left( a\sigma_a^{+} +a^\dagger\sigma_a^{-}\right),
\end{align}
Resetting the ancilla ensures we can model the energy loss of the cavity. This repeated reset effectively mimics emission in free space. A collision of duration $\tau$ is applied once per time step $\delta t$ reproduces the cavity decay rate $\kappa=g_{\rm anc}^2\tau^2/\delta t$. The approximation is valid when the collision time is short compared to $1/(g_{\rm anc}\sqrt{n})$ for all relevant photon numbers $n$. 
The details of the ancilla collision method and mapping of the cavity decay with JC-gate followed by ancilla reset is presented in Appendix~\ref{app:ancilla-collision}. 

Figure~\ref{fig:single_open_dicke} b compares the CV-DV ancilla-reset cavity simulation ($g=0.96$, $\kappa=27$) with the exact Dicke-ladder solution of $\dot{\rho}=\Gamma_{\mathrm{eff}}\mathcal{D}[J^-]\rho$, where $\Gamma_{\mathrm{eff}}=4g^2/\kappa$, for $N_{\mathrm{TLS}}=2$--$8$ initially excited emitters. The two approaches agree closely, with small deviations near the peak of $\langle J^+J^-\rangle/N_{\mathrm{TLS}}$, which grow with $N_{\mathrm{TLS}}$ as the parameter $2g\sqrt{N_{\mathrm{TLS}}}/\kappa$ increases.

The open Dicke model considered in this section has uniform emitter–cavity coupling. In the long-wavelength the ensemble size $L$ is much smaller than the relevant radiation wavelength, $kL <<1$—the emitters are spatially unresolved and couple through a single collective dipole, corresponding to a collective spin $S$, which for a fully-inverted initial state, a $S=N/2$ particle \cite{gross1982superradiance}. Within the bad-cavity approximation, this collective degree of freedom reproduces free-space collective dynamics but fails to reproduce spatial emission pattern. We next consider two closely related extensions. In Section~\ref{subsec:nonuniform_WW}, the emitter positions determine the coupling strengths through the cavity standing wave. In Section~\ref{subsec:multi_mode_Dicke}, several damped modes describe direction-dependent emission and the crossover from collective emission to independent emission in a spatially extended ensemble.

\subsection{Non-uniform coupling in the open Dicke model}
\label{subsec:nonuniform_WW}
\begin{figure}[!htb]
  \centering
  \includegraphics[width=\columnwidth]{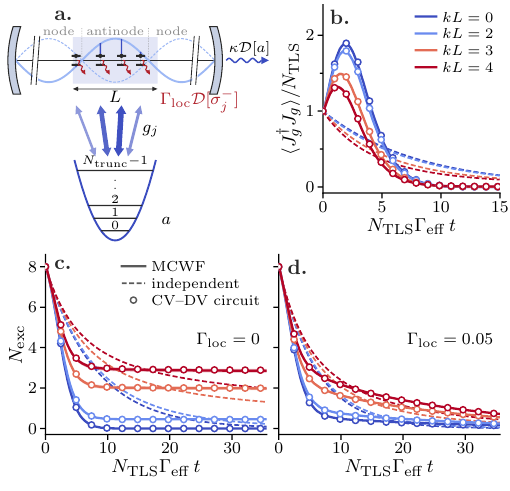}
  \caption{\justifying
  \textbf{Superfluorescence and trapped excitation with position disorder.} $N_{\mathrm{TLS}}=8$, $\kappa=27$.
  \textbf{a.}~The model describes emitter ensemble inside a cavity; the position of the atoms sets the interaction strength $\propto|g_j|$ schematically shown with arrows of varying width.
  \textbf{b.}~$\langle J_g^\dagger J_g\rangle/N_{\mathrm{TLS}}$ and \textbf{c.}~$N_{\rm exc}$ with cavity loss only;
  \textbf{d.}~$N_{\rm exc}$ with additional local emission.  Solid lines: Monte Carlo wave-function (MCWF) reference ($N_{\rm trunc}=6$); open circles: hybrid CV--DV circuit, run as quantum trajectories with a measured and reset ancilla ($\kappa\delta t=0.05$, $N_{\rm trunc}=3$);
dashed: independent emission with the same couplings. Both use the same $N_R=100$ position draws with 50 trajectories each; the shaded bands for the standard error over draws are very narrow and hardly visible.}
  \label{fig:nonuniform}
\end{figure}

The open Dicke model of the previous subsection assumes that all emitters couple to the cavity with the same strength. Real ensembles, however, are spatially extended. Here we place $N_{\mathrm{TLS}}$ initially excited emitters, resonant with a single lossy cavity mode, at random positions $x_j$ along its standing wave (Figure~\ref{fig:nonuniform}a). Positions that enter only through coupling phases, $g\,e^{i\mathbf k\cdot\mathbf r_j}$ as for a running-wave mode, would have no effect: within the RWA the local unitary $U=\exp\!\big(i\sum_j\mathbf k\cdot\mathbf r_j\,\sigma_j^+\sigma_j^-\big)$ removes them, commutes with the cavity loss, and changes $|e\cdots e\rangle$ only by a global phase. In a standing wave, however, the position sets the magnitude of the coupling, $g_j=g_0\cos(kx_j)$, which cannot be removed in this way.

Along the standing wave, an emitter at an antinode couples with maximum strength $|g_j|=g_0$, while one near a node, $kx_j=(2n+1)\pi/2$, barely couples to the cavity. Within the rotating-wave approximation, the Hamiltonian is
\begin{align}
H=\omega_c a^\dagger a+\frac{\omega_0}{2}\sum_j\sigma_j^z+\sum_j g_j\left(a^\dagger\sigma_j^-+a\,\sigma_j^+\right).
\label{eq:H_nonuniform}
\end{align}
Cavity loss and, where stated, local emission enter through the Lindblad terms $\kappa\mathcal D[a]$ and $\Gamma_{\rm loc}\mathcal D[\sigma_j^-]$. We work in the frame rotating at $\omega_c=\omega_0$, where the free terms drop out.

The emitter positions are drawn at random, independently and uniformly within a length $L$ centered on an antinode, $kx_j\in[-kL/2,kL/2]$, and all results are averaged over $N_R=100$ random sets of positions. Each set of positions gives one set of couplings $\{g_j\}$, so the average is over the distribution of coupling sets generated by uniformly random positions within $L$.
$kL\to0$ corresponds to emitters tightly confined near an antinode, while $kL=4$ ($L\approx0.64\lambda$), the largest spread used, covers the antinode and both adjacent nodes. Since spreading the emitters also lowers the total coupling $\sum_j g_j^2$, and with it the collective rate, each configuration is normalized to $\sum_j g_j^2=N_{\mathrm{TLS}}$. With this normalization, $kL$ changes only how a fixed total coupling is shared among the emitters.
The interaction in Equation~(\ref{eq:H_nonuniform}) is $a^\dagger J_g+aJ_g^\dagger$, so the cavity couples only to $J_g$ and the bad-cavity elimination of Section~\ref{subsec:single_mode} carries over with $J^-$ replaced by $J_g$:
\begin{align}
\dot\rho=\frac{4}{\kappa}\,\mathcal D[J_g]\rho,\qquad J_g=\sum_j g_j\sigma_j^-.
\label{eq:Jg}
\end{align}
With the normalization $\sum_jg_j^2=N_{\mathrm{TLS}}$, the mean single-emitter rate is $\Gamma_{\rm eff}=4\bar g^2/\kappa$ with $\bar g^2=\sum_jg_j^2/N_{\mathrm{TLS}}=1$.
Expanding the dissipator gives
\begin{align}
\frac{4}{\kappa}\mathcal D[J_g]\rho=\sum_{i,j}\Gamma_{ij}\Big(\sigma_j^-\rho\,\sigma_i^+-\tfrac12\{\sigma_i^+\sigma_j^-,\rho\}\Big),
\label{eq:decay_matrix}
\end{align}
so $\Gamma_{ij}=\frac{4g_ig_j}{\kappa}$ is the decay matrix of the emitters. In matrix form, $\Gamma=(4/\kappa)\,\bm{g}\,\bm{g}^{\mathsf T}$ with $\bm{g}=(g_1,\dots,g_N)^{\mathsf T}$ is an $N_{\mathrm{TLS}}\times N_{\mathrm{TLS}}$ matrix of rank one. Its only nonzero eigenvalue, $4\sum_jg_j^2/\kappa$, belongs to the eigenvector $\bm{g}$, that is, to the bright operator $J_g$; the other $N_{\mathrm{TLS}}-1$ eigenvalues vanish, so no other combination of the $\sigma_j^-$ is damped by the cavity. States annihilated by $J_g$ are therefore dark: they do not decay through the cavity. Because $\Gamma$ is rank one, all emitters still share a single radiative channel.
The cavity photon number follows $\langle a^\dagger a\rangle\sim \langle J_g^\dagger J_g\rangle$ after a filling transient of duration $\sim2/\kappa$, and we use $\langle J_g^\dagger J_g\rangle$, the coupling-weighted generalization of $\langle J^+J^-\rangle$, and the remaining emitter excitation $N_{\rm exc}=\sum_j\langle\sigma_j^+\sigma_j^-\rangle$ as observables. 

Non-uniform $g_j$ break the permutation symmetry, so the dynamics leave the $(N_{\mathrm{TLS}}+1)$-dimensional Dicke manifold and every emitter must be kept as a separate two-level system. Figure~\ref{fig:nonuniform}b shows $\langle J_g^\dagger J_g\rangle/N_{\mathrm{TLS}}$ in the bad-cavity regime of Section~\ref{subsec:single_mode} ($\kappa=27$) for $N_{\mathrm{TLS}}=8$ emitters and spreads $kL=0$--$4$, which cover the range from uniform coupling to the most uneven distribution of $|g_j|$. Independent emission with the same couplings (dashed) decays monotonically from $1$, so a rise above $1$ is the superfluorescent peak; it requires inter-emitter correlations $\langle\sigma_i^+\sigma_j^-\rangle>0$ that build up during the evolution. For uniform coupling the simulation reproduces the delayed superfluorescent burst of the previous subsection, peaking at $1.90$ times the initial value. As the emitters spread, the burst becomes weaker and earlier, but it survives over the whole range ($1.32$ at $kL=4$). For $N_{\mathrm{TLS}}=4$ the suppression is stronger, and the burst nearly vanishes at the largest spreads. Superfluorescence is therefore weakened, but not destroyed, by position disorder, and it becomes more robust as $N_{\mathrm{TLS}}$ grows.

Figure~\ref{fig:nonuniform}c shows the second consequence of broken permutation symmetry: a remaining emitter excitation in the long-time limit.
Uniformly coupled emitters ($kL=0$) release all their excitation, because the fully inverted state remains in the Dicke ladder. For $kL>0$ part of the state overlaps with the dark states of $J_g$ and stays trapped: at $kL=4$, $N_{\rm exc}\approx2.85$ of $8$ excitations remain at $N_{\mathrm{TLS}}\Gamma_{\rm eff}t=36$, and $N_{\rm exc}$ changes by less than $0.1$ after $N_{\mathrm{TLS}}\Gamma_{\rm eff}t=10$. The trapped excitation sits mostly on weakly coupled emitters near a node. Collectivity thus both accelerates emission (the superradiant burst) and blocks part of it (subradiant, dark-state trapping); the dashed independent-emission reference shows neither effect.  
 Because all emitters share one radiative channel for any set of $g_j$, a single cavity mode keeps the emission collective despite spatial disorder, unlike the multimode, free-space setting of Section~\ref{subsec:multi_mode_Dicke}, where increasing the emitter separation drives the ensemble towards independent emission.

Cooperative emission is weakened in the presence of local emission $\Gamma_{\rm loc}$ (Figure~\ref{fig:nonuniform}d): the burst is weakened more as the spatial extent increases, and it appears sooner (Appendix~\ref{app:nonuniform_more}). The local emission channel removes the dark states, so the excitation that was trapped at long times, $N_{\rm exc}(t\to\infty)$ in Figure~\ref{fig:nonuniform}c, is released at the slow local rate $\Gamma_{\rm loc}$ per excitation. For uniform coupling ($kL=0$), $\langle J_g^\dagger J_g\rangle/N_{\mathrm{TLS}}$ peaks at $1.62$ at $N_{\mathrm{TLS}}\Gamma_{\rm eff}t=1.66$ with $\Gamma_{\rm loc}=0.05$, compared with $1.88$ at $N_{\mathrm{TLS}}\Gamma_{\rm eff}t=1.90$ without local emission. An experiment recording the emitted intensity would therefore see the burst followed by a slow subradiant tail. In the bad-cavity regime considered here, dephasing and inhomogeneous broadening, not included in our model, would likewise act on each emitter separately and reduce the burst. These are the same mechanisms that limit superfluorescence in the perovskite model of Section~\ref{sec:Phonon_ind_SF}, where the phonon-mediated solitonic state is proposed to suppress dephasing. 
Because non-uniform couplings break the permutation symmetry, an exact classical simulation requires a state vector of dimension $2^{N_{\mathrm{TLS}}}N_{\rm trunc}$  for trajectory-based classical emulation. However, the symmetry breaking does not impact an hybrid CV--DV implementation cost, the disorder only changes the angles $\theta_j=g_j\,\delta t$ of the $N_{\mathrm{TLS}}$ Jaynes--Cummings gates , and cavity loss uses the same reset-ancilla collision model. Away from the bad-cavity limit the cavity holds more photons, so a qubit-only device needs a larger Fock-level truncation, whose entangling-gate cost grows with $N_{\rm trunc}$ (Section~\ref{sec:CV_DV_cost}). In free space, additional decay channels come from the many field modes; Section~\ref{subsec:multi_mode_Dicke} takes a first step with three damped modes.

\subsection{Multi-mode open Wigner-Weisskopf model} 
\label{subsec:multi_mode_Dicke}

\begin{figure*}[!htb]
  \centering
  \begin{minipage}[c]{0.50 \linewidth}
    \centering
    \begin{tikzpicture}
      \node[inner sep=0pt] (img1) {\includegraphics[width=\linewidth]{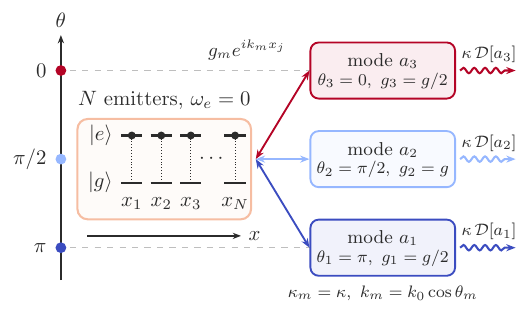}};
      \node[anchor=north west, inner sep=0pt] at (img1.north west) {\textbf{a.}};
    \end{tikzpicture}
  \end{minipage}\hfill
  \begin{minipage}[c]{0.48\linewidth}
    \centering
    \begin{tikzpicture}
      \node[inner sep=0pt] (img2) {\includegraphics[width=\linewidth]{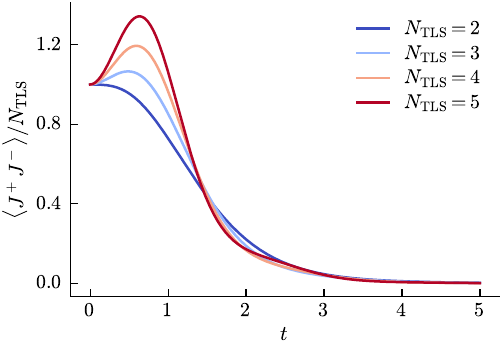}};
      \node[anchor=north west, inner sep=0pt] at (img2.north west) {\textbf{b.}};
    \end{tikzpicture}
  \end{minipage}
  \caption{\justifying\textbf{Multimode open Wigner-Weisskopf model.}
  \textbf{a.}~Each TLS couples to three damped bosonic modes, we use qubit ancilla collision model to model the cavity decay.   \textbf{b.}~Normalized collective correlation $\langle J^+J^-\rangle/N_{\mathrm{TLS}}$ for the inverted emitters ($\omega_0=0$) coupled to three damped modes 
    $k_m=k_0(-1,0,1)$ with $k_0=2\pi/\lambda$, mode-dependent coupling $g_m=(0.37,0.74,0.37)$, decay rates $\kappa=4.0$ and time step $\delta t=0.02$. For $N_{\mathrm{TLS}}\geq3$ a superfluorescent burst appears whose height grows with $N_{\mathrm{TLS}}$, followed by a
    faster decay.}
  \label{fig:multimode}
\end{figure*}

As shown in Section~\ref{subsec:nonuniform_WW}, coupling phases that depend on the emitter positions, as for a single running-wave mode, are removed by a local unitary within the RWA and leave the dynamics unchanged. The positions still appear in observables written in terms of the original operators. With $\tilde{\sigma}_i^-=e^{-ikx_i}\sigma_i^-$, for example,
\[
\langle\sigma_i^+\sigma_j^-\rangle
=e^{-ik(x_i-x_j)}
\langle\tilde{\sigma}_i^+\tilde{\sigma}_j^-\rangle,
\]
which determines the phase pattern of the emitted light. We will consider a multi-mode toy model in this subsection and investigate this phase pattern.

\begin{figure*}[htbp]
    \centering
    \begin{tikzpicture}
        \node[anchor=south west, inner sep=0pt] (img1) at (0,0)
            {\includegraphics[width=\linewidth]{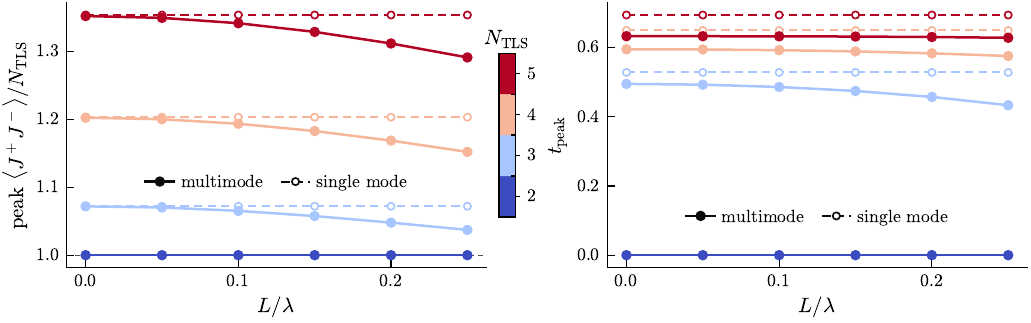}};
        \begin{scope}[x={(img1.south east)}, y={(img1.north west)}]
            \node[anchor=north west, font=\bfseries] at (0.00, 1.00) {a.};
            \node[anchor=north west, font=\bfseries] at (0.535, 1.00) {b.};
        \end{scope}
    \end{tikzpicture}\\[4pt]
    \begin{minipage}[b]{0.49\linewidth}
        \centering
        \begin{tikzpicture}
            \node[inner sep=0pt] (img2) {\includegraphics[width=\linewidth]{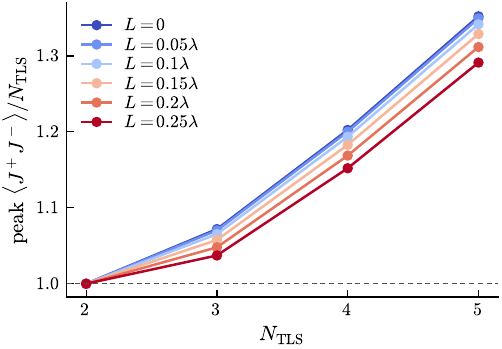}};
            \node[anchor=north west, inner sep=0pt, font=\bfseries] at (img2.north west) {c.};
        \end{tikzpicture}
    \end{minipage}
    \hfill
    \begin{minipage}[b]{0.48\linewidth}
        \centering
         \begin{tikzpicture}
           \node[anchor=south west, inner sep=0pt] (img3) at (0,0)
            {\includegraphics[width=\linewidth]{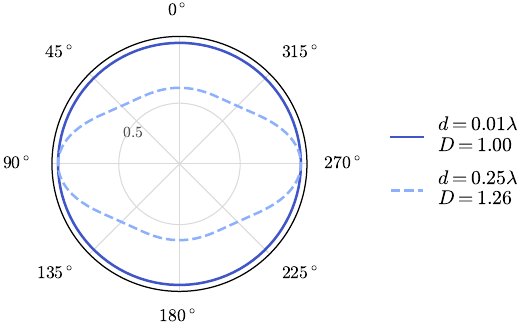}};
        \begin{scope}[x={(img3.south east)}, y={(img3.north west)}]
            \node[anchor=north west, font=\bfseries] at (0.02, 1.175) {d.};
        \end{scope}
    \end{tikzpicture}
    \end{minipage}
    \caption{\justifying\textbf{Collective emission in the multimode open WW model.}
    $N_{\mathrm{TLS}}$ initially inverted emitters are evenly spaced over a length $L$ and couple to three damped modes propagating backward, perpendicular and forward along the emitter line, $k_m=k_0\cos\theta_m=k_0(-1,0,1)$ with $k_0=2\pi/\lambda$. All modes are resonant with the emitters and have equal decay rate $\kappa=4$ and the couplings $g_m=(0.37,0.74,0.37)$. Dashed lines with open symbols show a single mode with the same total decay rate ($\kappa=4$).   
    \textbf{a.}~Peak normalized collective correlation $\langle J^+J^-\rangle/N_{\mathrm{TLS}}$ versus
    $L/\lambda$. In the multimode model the burst weakens as the ensemble spreads, whereas in the single-mode model it is independent of $L$. For $N_{\mathrm{TLS}}=2$ no burst occurs.
    \textbf{b.}~Time of the peak, $t_{\mathrm{peak}}$, versus $L/\lambda$.  In the multi-mode model, the peak appears earlier compared to the single-mode model.
    \textbf{c.}~Peak of $\langle J^+J^-\rangle/N_{\mathrm{TLS}}$ versus $N_{\mathrm{TLS}}$ for $L/\lambda=0$--$0.25$ in the multimode model.     \textbf{d.}~Far-field intensity $I(\theta)/I_{\max}$ of $N_{\mathrm{TLS}}=4$ emitters with spacing $d=0.01\lambda$ (solid) and $d=0.25\lambda$ (dashed) at the time of maximum coherence. $\theta$ is measured from the emitter line and $D$ is the directivity, Equation~(\ref{eq:far_field2}). The point-like ensemble emits isotropically, while the extended one shows weakly directed emission perpendicular to the array ($D=1.26$).
    }
    \label{fig:multimode_corr}
    
\end{figure*}

For an extended ensemble, the angular distribution of the emitted light follows from the inter-emitter coherences through the far-field intensity
\begin{align}
    I_{\bm{k}}(\hat{\bm{n}}) & \propto
    \langle\bm{E}^-(\hat{\bm{n}},t) \bm{E}^+(\hat{\bm{n}},t)\rangle \nonumber\\
    &= \sum_i C_{ii}+ \sum_{i\neq j}C_{ij} e^{ik\hat{\bm{n}}\cdot(\bm{r}_i-\bm{r}_j)},
    \label{eq:far_field1}
\end{align}
where $\bm{E}^{+}(\hat{\bm{n}},t)\propto\sum_j e^{-ik\hat{\bm{n}}\cdot\bm{r}_j}\,\sigma_j^-(t)$ and $\bm{E}^{-}=(\bm{E}^{+})^\dagger$ are the positive- and negative-frequency components of the far field radiated by the emitters, $C_{ij}=\langle\sigma_i^+\sigma_j^-\rangle$, $\hat{\bm{n}}$ is the unit vector pointing from the ensemble towards the detector, and \(\bm{r}_i\) is the position of emitter $i$. We assume isotropic emitters in the far field, so that the dipole radiation pattern only contributes a constant prefactor.

In free space, however, the ensemble couples to a continuum of modes, giving rise to a distance-dependent decay~\cite {lehmberg1970radiation,asenjogarcia2017exponential}. Consequently, emitter spacing affects the degree of cooperative emission, not merely its direction. We therefore introduce multiple modes with the same wavelength but different directions.  

We consider emitters placed along a line, a mode propagating at angle $\theta_m$ to the line couples through $g_m e^{ik_mx_j}$ with
\begin{align}
  k_m = k_0\cos\theta_m .
\end{align}
We use three modes propagating backward, perpendicular and forward along the line, $\theta_m=\pi,\pi/2,0$, i.e.\ $k_m=k_0(-1,0,1)$. All modes are resonant with the $N_{\mathrm{TLS}}$ emitters and share the same loss rate $\kappa$, and the couplings $g_m\propto\sqrt{w_m}$ with $w_m=(1,4,1)/6$ weight each direction by the solid angle it represents. Since the three phase patterns cannot be eliminated by a single local transformation, the emitter spacing now influences both the emission geometry and the dynamics, bringing the model closer to free-space behavior.

This multi-mode setup (Figure~\ref{fig:multimode}a) not only captures some of the key features of free-space emission but also suppresses the recurrences that can return energy to the system in the lossless multi-mode case discussed in Section~\ref{sec:Wigner-Weisskopf}. The collective correlation $\langle J^+J^-\rangle$ in Figure~\ref{fig:multimode}b shows a superfluorescent burst growing with $N_{\rm TLS}$, and no recurrence occurs within the simulated time window.

Figure~\ref{fig:multimode_corr} shows how the collective dynamics in the multimode model change as a fixed number of emitters is spread over a length $L$. For $N_{\mathrm{TLS}}\geq 3$, the quantity $\langle J^+J^-\rangle/N_{\mathrm{TLS}}$ rises above its initial value, indicating the emergence of a superfluorescent burst. However, the burst becomes weaker as $L/\lambda$ increases (Figure~\ref{fig:multimode_corr}a and c). It also occurs slightly earlier for more extended ensembles (Figure~\ref{fig:multimode_corr}b), with the effect being most noticeable for the smallest ensemble that exhibits a burst. Figure~\ref{fig:multimode_corr}c shows the peak burst strength as a function of the number of emitters. As expected, the burst becomes stronger with increasing $N_{\mathrm{TLS}}$ for all values of $L$, although this enhancement becomes less pronounced as the ensemble grows in spatial extent. Thus, even with only a few damped modes, the multimode model captures an important feature of free-space superfluorescence: spatially extended ensembles exhibit weaker collective emission than point-like ones. In the standing-wave model of Section~\ref{subsec:nonuniform_WW} this weakening comes from the spread of coupling magnitudes; here all emitters couple to each mode with the same magnitude, and it comes from position-dependent phases that cannot be matched to all three modes at once.

Figure~\ref{fig:multimode_corr}d shows the angular intensity pattern for $N_{\mathrm{TLS}}=4$ emitters with nearest-neighbor spacings $d=0.01\lambda$ and $d=0.25\lambda$. The patterns are evaluated from the far-field intensity, Equation~(\ref{eq:far_field1}), at the time of maximum inter-emitter coherence. Since all modes share the wavelength $\lambda$, a single pattern describes the emission.

We quantify the emission directionality using the directivity
\begin{align}
  D&=\frac{I_{\max}}{\langle I\rangle_\Omega},\nonumber\\
  \langle I\rangle_\Omega=\frac{1}{4\pi}\int I(\hat n)\,d\Omega
  &=\frac12\int_0^{\pi}I(\theta)\sin\theta\,d\theta ,
  \label{eq:far_field2}
\end{align}
where the last expression follows from the azimuthal symmetry of a linear array. An isotropic emission pattern has $D=1$, while larger values indicate stronger directionality. For $d=0.01\lambda$, the emission is isotropic, with $D=1.00$, as expected for a nearly point-like ensemble. Increasing the spacing to $d=0.25\lambda$ produces a weakly directional pattern, with $D=1.26$, and the emission is strongest perpendicular to the array. Thus, increasing the emitter spacing makes the radiation pattern more directional, even though the inter-emitter coherence decreases. Strong directionality is expected from more extended samples containing many emitters~\cite{rehler1971superradiance, Masson2022}. 

\section{Superfluorescence from Exciton-phonon correlation in perovskite}
\label{sec:Phonon_ind_SF}

We study a Hamiltonian describing exciton–phonon and exciton–photon interactions in a lead-halide perovskite~\cite{biliroglu2025unconventional}. Linear exciton–phonon coupling contributes to polaron formation~\cite{miyata2017large, biliroglu2025unconventional}, while quadratic coupling promotes lattice deformation and the formation of a collective solitonic state. By suppressing thermal dephasing, this state helps excitons maintain coherence and emit light collectively, even at relatively high temperatures.

We consider excitons coupled to the radiation field and to lattice vibrations (phonons), described by the Hamiltonian

\begin{align}\label{eq:SF_Ham_main}
    H &= H_{\mathrm{ex}} + H_{\mathrm{phon}} + H_{\mathrm{phot}} \nonumber \\
      &+ H_{\mathrm{ex\text{-}phon}}^{(1)} + H_{\mathrm{ex\text{-}phon}}^{(2)}
      + H_{\mathrm{ex\text{-}phot}}.
\end{align}
The first three terms are the free exciton, phonon, and photon energies; the last three are the first- and second-order exciton--phonon interactions and the exciton--photon interaction.

The exciton term
\begin{align}
  H_{\rm ex}=\sum_{n=1}^{N_{\rm TLS}}\omega_n\,\sigma_n^+\sigma_n^-
\end{align}
contains the transition frequency $\omega_n$ of each exciton. Allowing $\omega_n$ to vary with $n$ introduces inhomogeneous broadening of the ensemble. The lattice is described by a single rocking mode,
\begin{align}
  H_{\rm phon}=\sum_{\bm{k}}\omega_{\bm{k}}b_{\bm{k}}^\dagger b_{\bm{k}} ,
\end{align}
of which we keep only the $\bm{k}=\bm{0}$ mode, $H_{\rm phon}=\omega_{0,\,\text{phonon}}\,b^\dagger b$. The reason to consider only the $\bm{k}=\bm{0}$ mode is that the system under consideration is in the solitonic phase where the excitons are localized in the same spatial region. The radiation field
$H_{\rm phot}=\sum_{\bm{q}}\omega_{\bm{q}}a_{\bm{q}}^\dagger a_{\bm{q}}$
couples to the excitons in the rotating-wave approximation through
\begin{align}
  H_{\rm ex\text{-}phot}=\sum_{n,\bm{q}}\big(h_{n\bm{q}}\,\sigma_n^+a_{\bm{q}}
  +h_{n\bm{q}}^*\,\sigma_n^-a_{\bm{q}}^\dagger\big).
\end{align}
Here $h_{n\bm{q}}$ is the coupling of exciton $n$ to photon mode $\bm{q}$. This term conserves the total number of excitations $\sum_n \sigma_n^{+}\sigma_n^{-} + \sum_{\bm{q}} a_{\bm{q}}^{\dagger}a_{\bm{q}}$ and is the only term responsible for radiative decay of the ensemble.

\begin{align}\label{H_exphon1}
    H_{\mathrm{ex\text{-}phon}}^{(1)}
    = \sum_{m=1}^{N_\mathrm{TLS}} \sum_{n=1}^{N_\mathrm{TLS}}
      \sigma_m^{+} \sigma_n^{-}
      \Big( g_{mn}^{(1)} b + g_{mn}^{(1)*} b^{\dagger} \Big)
\end{align}
is the first-order (linear) exciton--phonon coupling, which is Hermitian provided $g^{(1)}_{mn}=g^{(1)}_{nm}$. The diagonal terms $m=n$ displace the lattice equilibrium and produce the polaron shift, while the off-diagonal terms $m\neq n$ describe a phonon-mediated exchange between excitons, which acts as an attractive interaction and synchronizes their phases.

\begin{align}\label{H_exphon2}
    H_{\mathrm{ex\text{-}phon}}^{(2)}
    = \sum_{n=1}^{N_\mathrm{TLS}} \sigma_n^{+} \sigma_n^{-}
      \Big( g_n^{(2)} b + g_n^{(2)*} b^{\dagger} \Big)^{2}
\end{align}
is the second-order (quadratic) exciton-phonon coupling.\\

In our CV-DV framework, we eliminate the radiation field, which then appears as collective emission at
rate $\gamma_{\rm SR}$. Together with pure exciton dephasing at rate $\gamma_\phi$ and
damping of the rocking mode, the dynamics follows
\begin{align}
  \dot\rho&=-i[H_{\rm s},\rho]
  +\gamma_{\rm SR}\,\mathcal D[J^-]\rho \nonumber \\
  &+\frac{\gamma_\phi}{2}\sum_n\mathcal D[\sigma_z^{(n)}]\rho
  +2\kappa\,\mathcal D[b]\rho ,
  \label{eq:SF_master}
\end{align}
where $H_{\rm s}$ is Equation~(\ref{eq:SF_Ham_main}) without the photon terms and
$\mathcal D[L]\rho=L\rho L^\dagger-\tfrac12\{L^\dagger L,\rho\}$. We also consider $g^{(1)}_{mn}=g_1$ and $g^{(2)}_n=g_2$. The
prefactors give coherence decay at $\gamma_\phi$ and lattice-amplitude decay at
$\kappa$, as in Reference~\cite{biliroglu2025unconventional}. In this section we set $\hbar=1$ and express time in ps and all rates and frequencies in ps$^{-1}$ (rad\,ps$^{-1}$ for $\omega_0$ and $\sigma$) which connect to the experiment.

\begin{figure*}
    \centering
    \includegraphics[width=\linewidth]{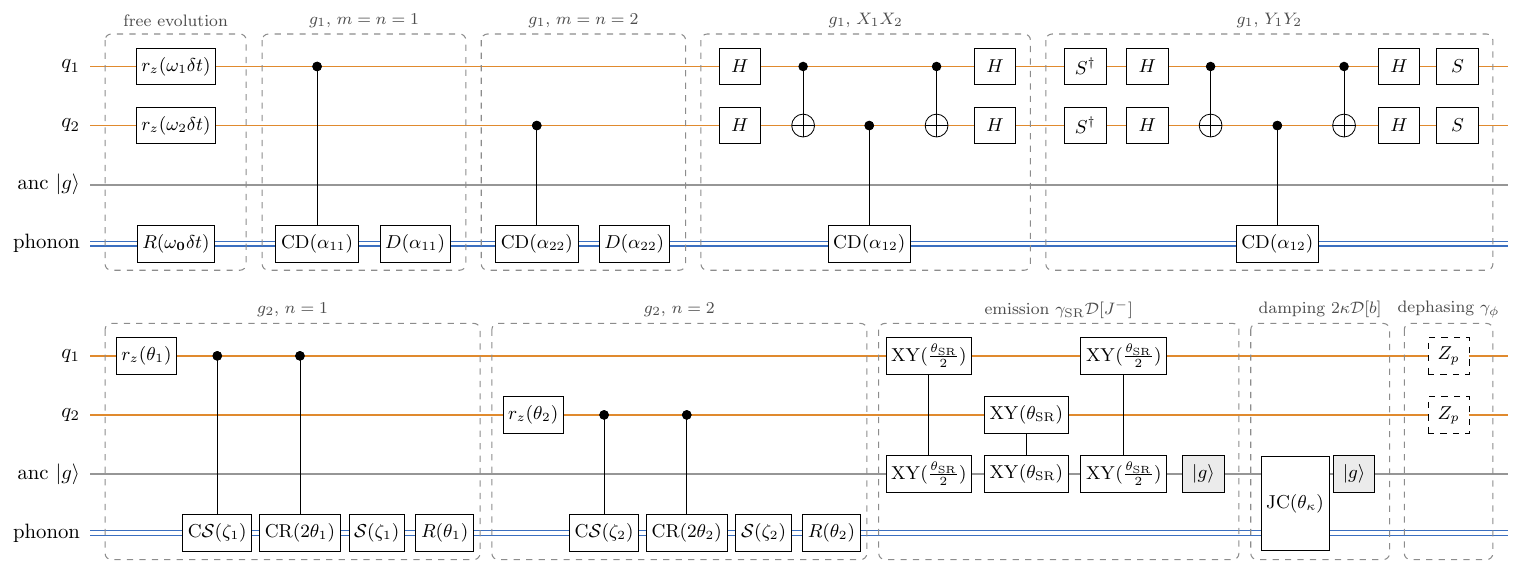}
    \caption{\justifying\textbf{Exciton-phonon circuit with various dissipation channels.} One Trotter step of the exciton-photon-phonon system, with excitons as qubits (shown for $N_{\rm TLS}=2$) and the rocking mode as the qumode (phonon).  The gates are grouped as free evolution, first-order exciton--phonon coupling (same-exciton terms and exciton pairs, shown for one pair and repeated for all), quadratic coupling, and the three dissipation channels. Collective emission uses the exchange gates $\mathrm{XY}(\varphi)=\exp[-i\varphi(\sigma_n^-\sigma_a^++\sigma_n^+\sigma_a^-)]=\exp[-i\tfrac{\varphi}{2}(X_nX_a+Y_nY_a)]$, a partial-iSWAP gate, with $\theta_{\rm SR}=\sqrt{\gamma_{\rm SR}\delta t}$. Collective emission and phonon damping use collisions with an ancilla that is reset after each collision, and dephasing applies $Z$ to each exciton independently with probability $p$. Gate arguments $\alpha_{mn}$, $\zeta_n$ and $\theta_n$ are defined in Appendix~\ref{app_lmp_gate_decompose}; $\theta_\kappa=\sqrt{2\kappa\,\delta t}$, and $p$ is given in the text.
    }
    \label{fig:epp_ckt}
\end{figure*}

\begin{figure}
    \centering
    \begin{tikzpicture}
        \node[anchor=south west, inner sep=0] (img) at (0,0)
            {\includegraphics[width=1.0\linewidth]{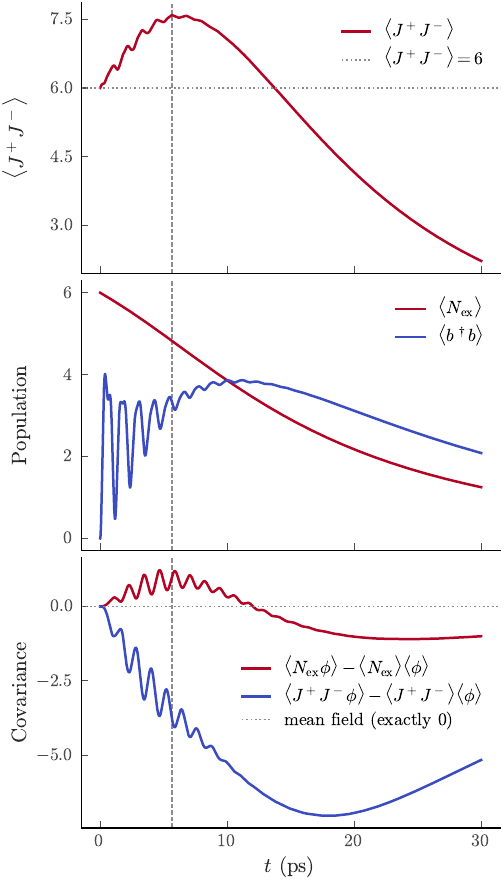}};
        \begin{scope}[x={(img.south east)}, y={(img.north west)}]
            \node[anchor=north west, font=\bfseries] at (0.00, 1.000) {a.};
            \node[anchor=north west, font=\bfseries] at (0.00, 0.667) {b.};
            \node[anchor=north west, font=\bfseries] at (0.00, 0.333) {c.};
        \end{scope}
    \end{tikzpicture}
    \caption{\justifying\textbf{Exciton--phonon--photon superfluorescence.}
    The parameters are $N_{\rm TLS}=6$, $\omega_{0,\rm phonon}/2\pi=0.5$~ps$^{-1}$, $\kappa=0.2$~ps$^{-1}$, $\gamma_{\rm SR}=0.03$~ps$^{-1}$, $g_1=2.0$~ps$^{-1}$, $g_2^2=0.5$~ps$^{-1}$, $T_2=20.0$~ps and inhomogenous broadening $\sigma = \mathcal{N}(0, 4.07 )\,\text{rad/ps} $($\hbar=1$). \textbf{a.} Time evolution of the collective intensity, $\langle J^+J^-\rangle$. \textbf{b.} Time evolution of the exciton and phonon populations. The sudden exciton force at $t=0$ displaces the lattice from its initial equilibrium, inducing oscillations around a new equilibrium position, which is increased by the quadratic exciton--phonon coupling. These oscillations rapidly decay due to lattice damping and the dephasing. The phonon population then decreases gradually as the excitons undergo radiative decay. \textbf{c.} Exciton--lattice correlations as a function of time. These correlations remain finite throughout the simulated time window. }

    \label{fig:phonon_SF}
\end{figure}

\begin{figure}
    \centering
    \includegraphics[width=1.0\linewidth]{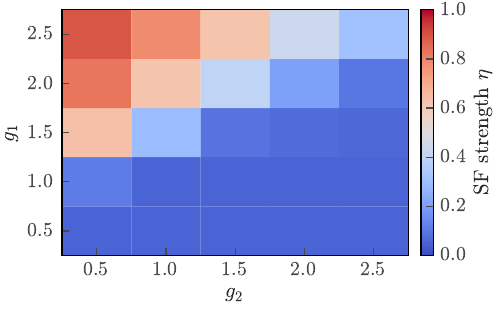}
    \caption{\justifying\textbf{Superfluorescence strength.} SF strength across the $g_1-g_2$ plane. Other parameters remain the same: $N_{\rm TLS}=6$, $\omega_{0,\rm phonon}/2\pi=0.5$~ps$^{-1}$, $\kappa=0.2$~ps$^{-1}$, $\gamma_{\rm SR}=0.03$~ps$^{-1}$ and inhomogenous broadening $\sigma = \mathcal{N}(0, 4.07 )\,\text{rad/ps}$.} 
    \label{fig:SF_strength}
\end{figure}

On the hybrid processor, the excitons are encoded in qubits, while the rocking mode is represented by a single qumode. The dynamics governed by Equation~\eqref{eq:SF_master} are simulated using the Trotterized circuit shown in Figure~\ref{fig:epp_ckt}. Using $\sigma_n^+\sigma_n^-=(1+Z_n)/2$, the terms in $H_{\rm s}$ can be expressed in terms of native hybrid gates. The free exciton and phonon terms correspond to qubit and qumode rotations, respectively. For the linear coupling, the same-exciton terms ($m=n$) give rise to a displacement and a conditional displacement of the lattice for each exciton. The exchange terms ($m\neq n$), $\tfrac{g_1}{2}(X_mX_n+Y_mY_n)(b+b^\dagger)$, can be factorized exactly into two conditional displacements. Each conditional displacement is implemented between two CNOT gates, together with single-qubit basis changes. The quadratic coupling is implemented through conditional squeezing and conditional rotation gates acting on each exciton. The gate decomposition of various terms is provided in Appendix~\ref{app_lmp_gate_decompose}.
 
Dissipation is incorporated using the reset-ancilla collision model introduced in Section~\ref{subsec:single_mode}. Collective emission, $\gamma_{\rm SR}\mathcal D[J^-]$, is implemented through an exchange collision involving all excitons and the ancilla. The excitons decay into the photon modes, which act as an environment once they are eliminated. We represent this environment by an ancilla that interacts briefly with the excitons before being reset. Since the photon bath is initially in the vacuum state and each collision is short, the ancilla can absorb at most one excitation per step. Thus, only its two lowest levels are needed. A qubit is therefore sufficient to represent the ancilla, keeping the Hilbert space small. The same ancilla is then reset and reused for the other dissipation channels. Lattice damping, $2\kappa\mathcal D[b]$, is implemented through a Jaynes--Cummings collision between the qumode and the ancilla. Dephasing is implemented by applying random $Z$ gates to individual excitons with probability $p=\tfrac12\left[1-\exp(-\gamma_\phi\,\delta t)\right]$, reproducing the term $\tfrac{\gamma_\phi}{2}\sum_n\mathcal D[\sigma_z^{(n)}]$. The ancilla is reset after each collision. All results presented below are obtained from noiseless classical emulations of this circuit, with all excitons initially inverted in the presence of zero photon and phonon,a time step of $\delta t=0.01\,\mathrm{ps}$ and a Fock-space truncation of $N_{\rm trunc}=24$. 

Instead of treating the rocking mode classically, we evolve both the excitons and the lattice as quantum systems, following the Hamiltonian in our CV--DV circuit. The mean-field treatment may capture some aspects of the superfluorescent burst \cite{biliroglu2025unconventional}, but by construction it discards all exciton–lattice correlations by considering the phonon operators as c-numbers. Below, we observe that the quantum effects are not negligible.

In Figure~\ref{fig:phonon_SF}, we observe superfluorescence (SF) behavior in a system of six excitons. We calculate \(\langle J^+J^-\rangle\) and the phonon and exciton number densities as functions of time. The phonon number density shows early-time oscillations in response to sudden nonzero exciton density at $t=0$ within the crystal. These oscillations gradually disappear, after which the phonon number density exhibits a slower decay.

We evaluate two equal-time connected exciton--lattice correlators: the covariance of lattice displacement with exciton population, $C_N$, and the covariance of lattice displacement with the collective operator,  $C_J$.
\begin{align}
  C_N=\langle N_{\rm ex}\,\phi\rangle-\langle N_{\rm ex}\rangle\langle \phi\rangle,
  \nonumber \\
  C_J=\langle J^+J^-\phi\rangle-\langle J^+J^-\rangle\langle \phi\rangle
\end{align}
where, $\phi=b+b^\dagger$. Both the correlation between the exciton population and the rocking mode and that between $J^+J^-$ and the rocking mode remain significant throughout the time evolution shown in Figure~\ref{fig:phonon_SF}c. 

These correlations build up during the superfluorescent burst, reaching an exciton-lattice covariance of $|\langle J^+J^-\phi\rangle-\langle J^+J^-\rangle\langle\phi\rangle|\approx 7$, and decay slowly shortly after the burst. A nonzero covariance means that the lattice displacement is not the same for all exciton configurations. The quantum state can be viewed as a superposition of configurations with different collective excitation $J^+J^-$, and through the linear coupling each configuration pushes the lattice to its own displacement. Mean-field theory replaces these by an average value, so when $\langle\phi\rangle$ becomes small, the lattice no longer helps the excitons stay synchronized. In the quantum simulation, each excitonic configuration responds to its corresponding displacement, which can stay large even when the average is small. So, the nonzero exciton–lattice covariance shows the lattice remains synchronized longer than mean-field theory predicts which is consistent with the slow lattice relaxation reported in the double-pulse experiments~\cite{biliroglu2025unconventional}.

We next examine how the linear and quadratic couplings, $g_1$ and $g_2$, affect the SF dynamics (Figure~\ref{fig:SF_strength}). To quantify this, we compute a strength diagram of the SF behavior in the $g_1$--$g_2$ plane (Figure~\ref{fig:SF_strength}), using the full CV-DV gate-based simulation on a $5\times5$ grid with
$g_1,\,g_2 \in [0.5, 2.5]$. 
We quantify the SF strength by
\begin{align}
    \eta = \frac{P - N_{\mathrm{TLS}}}{P_{\mathrm{ref}} - N_{\mathrm{TLS}}},
\end{align}
where $P = \max_t \langle J^+J^-\rangle(t)$ is the peak collective intensity, since $\langle J^+J^-\rangle = N_{\mathrm{TLS}}$ when all excitons are excited. The reference peak $P_{\mathrm{ref}}$ is obtained for the ideal case with no frequency spread and no lattice coupling ($g_1=g_2=0$), keeping the same emission and dephasing. Subtracting $N_{\mathrm{TLS}}$ isolates the growth driven by inter-exciton correlations,
because $\langle J^+J^-\rangle = \sum_i \langle \sigma_i^+\sigma_i^-\rangle+ \sum_{i\neq j} \langle \sigma_i^+\sigma_j^-\rangle$ where the first term can only decrease from $N_{\mathrm{TLS}}$. Thus $\eta = 1$ corresponds to the ideal burst, while $\eta = 0$ means no collective enhancement, i.e., independent decay. We find that $\eta$ drops with increasing $g_2$. The $g_2$ term couples the lattice to the exciton number, so different numbers of excitons drive different lattice motion, which reduces the phase coherence between excitons. The $g_1$ term instead couples the lattice to the collective operator $J^+J^-$, acting on all excitons together and helping them stay synchronized.

The dynamics and SF behavior of this Hamiltonian can also be studied at higher temperatures in hybrid architecture. However, this requires a larger Fock-space truncation to accommodate more phonons and represent higher-temperature environments. Such simulations are computationally challenging on classical computers, but they may be feasible on hybrid quantum computers. This would allow testing whether SF behavior persists at high temperature. 
\\\\
\section{Conclusion}
 \label{sec:Conclusion} 
We have shown that the three ingredients that make superfluorescence difficult to simulate from first principles---irreversible photon loss, the spatial structure of the radiation field, and a quantized lattice mode---each map onto a small, fixed set of gates on a hybrid CV--DV processor. Increasing the number of field modes at fixed bandwidth pushes the `recurrence time' of the closed Wigner--Weisskopf model to later times, a reset ancilla removes the recurrences altogether, and coupling the emitters to several damped directional modes makes the burst and the emission pattern depend on the ensemble geometry. Each dissipative channel is modeled with a single ancilla that is reset and reused at every time step, so the number of qubits and qumodes is set by the emitters and modes of the model and does not grow with the simulated time.

In the single-mode models, spatial variation of the emitter--field couplings weakens the superfluorescent burst but preserves its collective character, because all emitters continue to decay through one shared channel; as a consequence, part of the excitation is trapped in dark states, about one third of it for $N_{\mathrm{TLS}}=8$ emitters at $kL=4$. Coupling the emitters to several directional modes instead reduces the collective decay itself as the ensemble becomes more extended, so that the spatial extent controls both the strength of the burst and the emission pattern. In the perovskite model, the quantum treatment of the lattice reveals exciton--lattice correlations that build up during the burst and are discarded in a mean-field description, and superfluorescence is rapidly suppressed as the quadratic exciton--phonon coupling increases.

These conclusions are based on noiseless classical emulations of small ensembles with fixed Fock-space truncations and Trotter steps. The few-mode description of free space omits coherent dipole--dipole interactions and does not reach fully independent emission, and the perovskite model retains a single rocking mode at zero temperature. The gate-count advantage applies directly to platforms with a native JC interaction; on dispersively coupled devices, it is reduced by the overhead of compiling the JC gate (Section~\ref{sec:CV_DV_cost}). The circuits are also deep. For the perovskite model with six excitons, one Trotter step acts on six exciton qubits, one qumode, and one ancilla qubit and contains 48 qubit--qumode conditional gates, 60 CNOT gates, 1 JC gate, 11 exciton–ancilla XY gates for the collective-emission collision, and 2 ancilla resets; the $30\,\mathrm{ps}$ window at $\delta t=0.01\,\mathrm{ps}$ requires 3000 such steps. A demonstration on current hybrid hardware will therefore require larger time steps, shorter time windows, and error mitigation.

Several directions remain for future work. A natural next step is the perovskite model at finite temperature, where many phonon states are required. Oscillator encodings are particularly well suited to this regime and would allow us to test whether the exciton--lattice correlations survive at the temperatures of the experiments~\cite{findik2021high, biliroglu2022room, biliroglu2025unconventional}. More generally, once such circuits run on hardware, a CV--DV simulator could serve as a testbed for collective emission. Couplings, sample geometry, and dissipation rates enter as circuit parameters that can be scanned systematically, whereas in experiment each change requires a different material, sample, or setup. Trapped-ion simulators have already been used in this way to tune vibronic and dissipative regimes that are hard to access in molecules.
For superfluorescence, such scans could indicate which ratios of linear to quadratic exciton--phonon coupling favor a strong burst, how the sample extent sets the burst strength and emission direction, and when a slow subradiant tail from trapped excitation should appear in time-resolved measurements. The exciton--phonon gate decomposition also extends to other spin--boson and electron--phonon models, such as the Holstein and Su--Schrieffer--Heeger models~\cite{holstein1959studies, su1979solitons}, and to the ultrastrong-coupling Dicke model~\cite{forndiaz2019ultrastrong, friskkockum2019ultrastrong}, whose counter-rotating terms can likewise be implemented with qubit-conditional displacements. Finally, we plan to simulate larger ensembles with more propagation directions and to run these circuits on noisy hybrid quantum hardware.

\section{Acknowledgments}
MA, IS and AFK would like to thank Kenan Gundogdu and Mustafa Türe for discussions at the early stage of the project. MA, JIT, AFK also would like to thank Herbert F. Fotso and Vincent Iglesias-Cardinale for discussions on mapping the model on qubit hardware. This work was supported by the U.S. Department of Energy, Advanced Scientific Computing Research, under contract number DE-SC0025384. The authors used Claude AI in Subsection~\ref{subsec:nonuniform_WW} to write MCWF code that cross-checks the circuit simulation data. MCWF is not the main focus of the paper. \\
\section*{Conflict of Interest}
The authors declare no conflict of interest.\\
\section*{Data Availability Statement}
The data that support the findings of this study and the code used to generate them are available from the corresponding author upon reasonable request.\\

\bibliographystyle{apsrev4-2} 
\raggedright
\bibliography{cv_dv}
\justifying

\clearpage
\onecolumngrid
\appendix
\renewcommand\thefigure{S\arabic{figure}}  
\renewcommand\thetable{S\arabic{table}}  
\setcounter{figure}{0}

\section{More results on collective emission with finite modes}
\label{app:WW_more}

\begin{figure}[!htb]
  \centering
  \includegraphics[width=\linewidth]{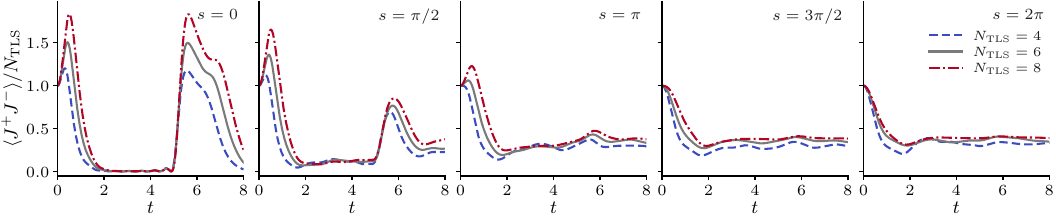}
  \caption{\justifying
    $\langle J^+J^-\rangle/N_{\rm TLS}$ with $N_q=9$ modes spanning $\omega_{\rm max}-\omega_{\rm min}=10$ and Fock truncation $N_{\rm TLS}+1$. The single-emitter rate is $\gamma$ with $N_{\rm TLS}\gamma=5.03$  and the time axes are directly comparable. }
  \label{fig:WW_N_comparison}
\end{figure}

Figure~\ref{fig:WW_N_comparison} compares the dynamics of Section~\ref{sec:Wigner-Weisskopf} for $N_{\rm TLS}=4$, $6$ and $8$ at fixed $N_{\rm TLS}\gamma$. All three sizes use the same random phase pattern, so emitters shared between sizes have identical phases. For identical phases, the burst grows with emitter number and peaks progressively later. It stays close to, but increasingly below, the peaks $\langle J^+J^-\rangle/N_{\rm TLS}=1.21$, $1.55$ and $1.91$ (at $t\approx0.17$, $0.28$ and $0.36$) of the rate equations for the Dicke-state populations under collective decay into a broadband continuum~\cite{gross1982superradiance},
\begin{align}
\dot P_n=\gamma\,(n+1)(N_{\rm TLS}-n)\,P_{n+1}-\gamma\,n(N_{\rm TLS}-n+1)\,P_n,\qquad
\langle J^+J^-\rangle=\sum_{n=0}^{N_{\rm TLS}}n(N_{\rm TLS}-n+1)\,P_n,
\label{eq:dicke_rate}
\end{align}
where $P_n$ is the probability of $n$\textsuperscript{th} excitations and $P_{N_{\rm TLS}}(0)=1$. The growing deficit is consistent with the bandwidth, fixed at about $2N_{\rm TLS}\gamma$, truncating a larger burst. The return near $t=2\pi/\delta\omega$ occurs at the same time for all three sizes and reaches the height of the corresponding burst, while the correlator between burst and return, although small, grows with $N_{\rm TLS}$. Larger ensembles also tolerate more phase disorder: at $s=\pi$ the burst is absent for $N_{\rm TLS}=4$ but for $N_{\rm TLS}=6$ and $8$, the burst disappears at $3\pi/2$.  These results come from a single phase pattern at three system sizes and do not by themselves establish a scaling law.

\section{Ancilla Collision Model for Bosonic-mode Loss}
\label{app:ancilla-collision}

In this appendix, we provide construction to model bosonic mode decay with a qubit ancilla collision model. We first describe the first order construction of the Kraus operators of the channel and use Stinespring dilation to find the unitary operation between qumode and ancilla-qubit interaction. Next, we find a gate that realize this target unitary operation within some approximation.

\subsection{Ancilla Collision Model}

The bosonic-mode loss at rate $\kappa$ is described by a single jump operator,
\begin{equation}
L=\sqrt{\kappa}\,a,
\label{eq:jump-op}
\end{equation}
We use the usual procedure of obtaining the Kraus operators from the jump operators \cite{lidar2019lecture}. For a short time step $\delta t$, the two Kraus operators with first order approximation in finite time step can be written
\begin{equation}
K_0=I-\frac{\delta t}{2}\,L^\dagger L=I-\frac{\kappa\,\delta t}{2}\,a^\dagger a, \qquad K_1=\sqrt{\delta t}\,L=\sqrt{\kappa\,\delta t}\,a,
\label{eq:kraus-prescription}
\end{equation}
The construction ensures trace-preservation to the first order in $\sqrt{\delta t}$.  $K_1$ describes a quantum jump: the loss of single bosonic excitation, and $K_0$ is the evolution without a jump. A bosonic excitation leaves the mode with probability $\mathrm{Tr}(K_1\rho K_1^\dagger)=\kappa\,\delta t\,\langle a^\dagger a\rangle$ per step. Losing two photons in one step requires two jumps and has probability $O(\delta t^2)$, so these two Kraus operators suffice at first order.

Equation~\eqref{eq:kraus-prescription} can be realized as a unitary $U$ acting jointly on the bosonic mode and a single ancillary qubit, prepared in $|0\rangle$ before each collision, such that tracing out the ancilla after the collision reproduces the Kraus map. Writing $U|\psi\rangle_{\rm mode}\otimes|0\rangle_{\rm anc} = (K_0|\psi\rangle)\otimes|0\rangle + (K_1|\psi\rangle)\otimes|1\rangle$ identifies the matrix elements of $U$ (in the ancilla basis $\{|0\rangle,|1\rangle\}$, output row / input column) as
\begin{equation}
\langle 0|U|0\rangle = K_0,
\qquad
\langle 1|U|0\rangle = K_1.
\end{equation}

Unitarity of $U$ on the full $\{|0\rangle,|1\rangle\}$ ancilla subspace then fixes the remaining block, describing the (unpopulated, but required for consistency) process in which the ancilla starts excited:
\begin{equation}
\langle 1|U|1\rangle = I - \frac{\kappa\,\delta t}{2}a^\dagger a = K_0,
\qquad
\langle 0|U|1\rangle = \sqrt{\kappa\,\delta t}\,a^\dagger = K_1^\dagger,
\end{equation}  
so that, to leading order in $\delta t$,
\begin{equation}
U
=
\begin{pmatrix}
K_0 & K_1^\dagger \\
K_1 & K_0
\end{pmatrix}
=
\begin{pmatrix}
I-\frac{\kappa \delta t}{2}a^\dagger a & \sqrt{\kappa \delta t}\,a^\dagger \\
\sqrt{\kappa \delta t}\,a & I - \frac{\kappa \delta t}{2}a^\dagger a
\end{pmatrix}
\;\approx\;
\begin{pmatrix}
I & \sqrt{\kappa \delta t}\,a^\dagger \\
\sqrt{\kappa \delta t}\,a & I
\end{pmatrix},
\label{eq:stinespring-U}
\end{equation}
where the diagonal correction $O(\kappa \delta t)$ is subleading relative to the off-diagonal terms, which are $O(\sqrt{\kappa \delta t})$.

\begin{figure}
    \centering
    \includegraphics[width=0.5\linewidth]{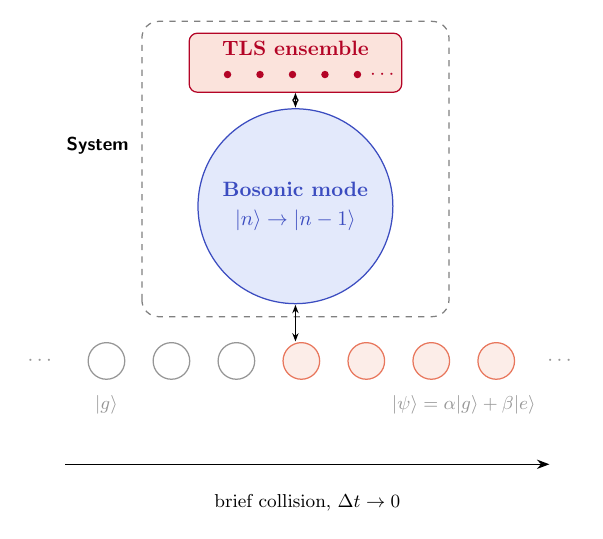}
    \caption{\justifying
    The system is a TLS ensemble coupled to a bosonic mode; only the bosonic mode touches the environment, modeled as a one-way stream of fresh ancilla qubits in $\lvert g\rangle$. Each ancilla briefly ($\tau \to 0$) and weakly interacts with the bosonic mode, $\lvert\psi\rangle = \alpha\lvert g\rangle + \beta\lvert e\rangle$, then departs forever. Since the environment is far larger than the system, collisions are uncorrelated, and discarding each ancilla reproduces the Lindblad dissipator for bosonic mode decay at rate $\kappa$.
}
    \label{fig:cavity_decay_collision_mode}
\end{figure}

The block-unitary of Equation~\eqref{eq:stinespring-U} is exactly what is generated, for short times, by the ancilla--mode Jaynes--Cummings Hamiltonian already introduced in the main text. 

Expanding the collision unitary $U = JC(\theta, \varphi) = \exp\left[-i\theta\left(e^{i\varphi}\sigma_- a^\dagger + e^{-i\varphi}\sigma_+ a\right)\right]$ to first order in $\delta t$ by setting $\theta=g_{\rm anc}\,\delta t$ and $\varphi=\pi/2$ for convenience, and reading off the ancilla-basis matrix elements exactly as before ($\sigma_a^+|0\rangle=|1\rangle$, $\sigma_a^-|1\rangle=|0\rangle$), we get
\begin{equation}
U(\delta t) \approx
\begin{pmatrix}
I & -\,g_{\rm anc}\,\delta t\,a^\dagger \\
\,g_{\rm anc}\,\delta t\,a & I
\end{pmatrix}.
\label{eq:jc-U}
\end{equation}
Matching the magnitude of the off-diagonal blocks in Equations~\eqref{eq:stinespring-U} and \eqref{eq:jc-U},
\begin{equation}
g_{\rm anc} = \sqrt{\kappa/\delta t}.
\end{equation}
The residual phase factor $-1$ in Equation~\eqref{eq:jc-U} is physically irrelevant: since the ancilla is reset (rather than reused coherently across collisions), only $|\langle 1|U|0\rangle|^2 = \kappa\,\delta t$ -- i.e.\ the per-collision jump probability enters the reduced dynamics of the mode after the ancilla is traced out, and this phase can equivalently be absorbed into a fixed redefinition of the ancilla's excited-state phase.

The resulting simulation protocol is: at each Trotter step of duration $\delta t$, (1) reset the ancilla qubit to $|0\rangle$; (2) apply the two-qubit(-mode) gate $U(\delta t)=\exp(-iH_{\rm anc}\delta t)$ coupling the ancilla to the qumode, with $g_{\rm anc}=\sqrt{\kappa/\delta t}$; (3) discard (or re-reset) the ancilla, tracing it out of the simulated state. Interleaving this three-step collision with the coherent, Trotterized evolution under the RWA Dicke Hamiltonian reproduces, to $O(\delta t)$ per step, the mode-loss dynamics generated by the jump operator of Equation~\eqref{eq:jump-op}, using only a single additional qubit throughout the simulation.

\begin{figure}
    \centering
    \includegraphics[width=\linewidth]{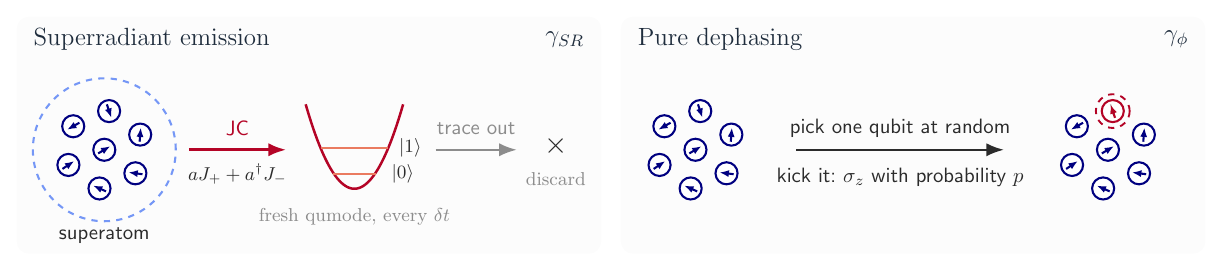}
    \caption{\justifying
    Schematic of the two dissipative channels. \textit{Left:} the $N_{TLS}$ excitons act as a superatom, collectively coupled to a bosonic mode via $JC \to aJ_+ + a^\dagger J_-$; swapping an excitation with a fresh ancilla each step and discarding it reproduces the Lindblad dissipator for superradiant emission at rate $\gamma_{SR}$. \textit{Right:} dephasing at rate $\gamma_\phi$ is instead a direct stochastic map. Each step, one qubit is picked at random and phase-kicked by $\phi$, reproducing $\rho \to (1-p)\rho + p\,\sigma_z\rho\sigma_z$ with $p = \tfrac{1}{2}\left[1-\exp(-\gamma_\phi\delta t)\right]$.}
    \label{fig:Decay_channels}
\end{figure}

\subsection{Lossy cavity as free space}

We can consider a lossy cavity as an effective representation of free space in the context of the Dicke model. Following the non-Hermitian Hamiltonian approach presented in~\cite{reiter2012effective}, we divide the Hilbert space into two subspaces: the ground state subspace and the excited state subspace. We define the ground state subspace as any atomic state tensored with the cavity vacuum state. The excited state subspace, on the other hand, consists of any atomic state tensored with a one photon cavity state. We do not consider states with more than one photon in the cavity because we assume that the cavity is highly lossy, so states with multiple photons are strongly suppressed.

The projection operators onto the ground and excited state subspaces are therefore given by
\begin{equation}
P_\text{g} = I_\text{at}\otimes|0\rangle_c\langle0|, \qquad
P_e = I_\text{at}\otimes|1\rangle_c\langle1|.
\end{equation}
We next move to a rotating frame at the common excitation frequency $\omega_{ex}$, using the transformation $U(t) = e^{i\omega_{ex}t\left(\sum_i\sigma_i^+\sigma_i^- +a^\dagger a\right)}$. In this rotating frame, the Hamiltonian becomes
\begin{equation}
H' = \sum_i\delta_i\sigma_i^+\sigma_i^-+\Delta a^\dagger a
+g(aJ_++a^\dagger J_-),
\end{equation}
where
\begin{equation}
\delta_i = \omega_i-\omega_{ex},
\qquad
\Delta = \omega_c-\omega_{ex}.
\end{equation}
In the absence of inhomogeneous broadening, we set $\delta_i=0$. Under the resonance condition, $\Delta=0$, and the Hamiltonian reduces to
\begin{equation}
H' = g(aJ_++a^\dagger J_-).
\end{equation}
We can then decompose the Hamiltonian into contributions acting within the two subspaces and terms that couple them,
\begin{equation}
H'=H_e+H_\text{g}+V_++V_-,
\end{equation}
where
\begin{equation}
H_e=P_eH'P_e=0,
\qquad
H_\text{g}=P_\text{g}H'P_\text{g}=0,
\end{equation}
and
\begin{equation}
V_+=ga^\dagger J_-,
\qquad
V_-=gaJ_+.
\end{equation}
The non-Hermitian Hamiltonian describing the excited state subspace then becomes, 
\begin{equation}
H_{\rm NH}
=H_\text{e}-\frac{i}{2}L^\dagger L
=-\frac{i\kappa}{2},
\end{equation}
where we have used the cavity loss jump operator $L=\sqrt{\kappa}a$ and $P_eL^\dagger LP_e=\kappa$ within the one-photon excited subspace. The corresponding inverse is therefore $H_{\text{NH}}^{-1}=\frac{2i}{\kappa}$ which makes the effective Hamiltonian from the effective operator formalism to zero ($H_{\rm eff}=0$) 
while the effective jump operator is
\begin{equation}
L_{\rm eff}
=L H_{NH}^{-1}V_+
=\frac{2ig}{\sqrt{\kappa}}aa^\dagger J_-.
\end{equation}
Since the effective operator acts entirely within the ground-state manifold, where the cavity is in the vacuum state, we have $aa^\dagger|0\rangle
=|0\rangle.$ Thus, within the ground-state manifold, $aa^\dagger$ acts as the identity, giving
\begin{equation}
L_{\rm eff}=\frac{2ig}{\sqrt{\kappa}}J_-.
\end{equation}
The resulting effective master equation for the atomic degrees of freedom is consequently
\begin{equation}
\dot{\rho}
=-i[H_{\rm eff},\rho]
+\mathcal{D}[L_{\rm eff}]\rho
=\mathcal{D}\left[\frac{2ig}{\sqrt{\kappa}}J_-\right]\rho.
\end{equation}
Because an overall phase of a jump operator does not affect the dissipator, this can be written as
\begin{equation}
\dot{\rho}
=\frac{4g^2}{\kappa}\mathcal{D}[J_-]\rho.
\end{equation}
For comparison, when all emitters are located at the same position, the free-space Dicke model can be described by the collective decay master equation
\begin{equation}
\dot{\rho}
=\Gamma_0\mathcal{D}[J_-]\rho.
\end{equation}
Thus, the lossy cavity reproduces the same collective dissipative structure as the free-space Dicke model, with an effective collective decay rate
\begin{equation}
\Gamma_{\rm cav}=\frac{4g^2}{\kappa}.
\end{equation}
By choosing the cavity parameters such that $\Gamma_{\rm cav}=\Gamma_0$, the lossy cavity can therefore simulate the collective decay of the free-space Dicke model.

\section{More results of Section~\ref{subsec:nonuniform_WW}}
\label{app:nonuniform_more}
\begin{figure}[h!]
    \centering
    \includegraphics[width=\linewidth]{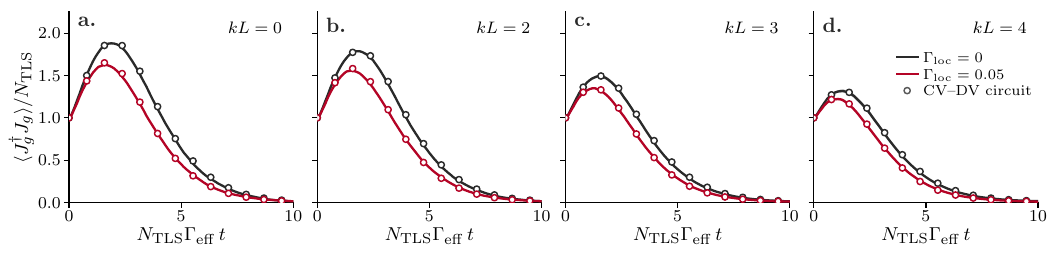}
    \caption{\textbf{Effect of local emission on the superfluorescent burst.} Comparison of $\langle J_g^\dagger J_g\rangle/N_{\mathrm{TLS}}$ for $N_{\mathrm{TLS}}=8$ and $\kappa=27$ with and without local emission.}
    \label{fig:local_emission}
\end{figure}

Figure~\ref{fig:local_emission} compares the cavity emission $\langle J_g^\dagger J_g\rangle/N_{\mathrm{TLS}}$ without local emission ($\Gamma_{\rm loc}=0$, as in Figure~\ref{fig:nonuniform}b) and with $\Gamma_{\rm loc}=0.05$ (as in Figure~\ref{fig:nonuniform}d). The local rate is small compared with the collective rate, $\Gamma_{\rm loc}/(N_{\mathrm{TLS}}\Gamma_{\rm eff})\approx0.04$. Local emission lowers the burst and shortens the superfluorescence delay time. For the colocated ensemble ($kL=0$) the peak is reduced by $14\%$, whereas for the largest spread considered ($kL=4$) it is reduced by only $7\%$. The delay time, i.e.\ the time of the peak, is shortened by about the same fraction for all spreads, $14$--$16\%$, equal within the statistical error: from $N_{\mathrm{TLS}}\Gamma_{\rm eff}t=1.88$ to $1.62$ for $kL=0$, and from $1.27$ to $1.07$ for $kL=4$.

In all four cases the peak stays above its initial value of $1$, so at this rate local emission weakens the superfluorescent burst but does not remove it. The CV--DV circuit (open circles) agrees with the MCWF reference to within $0.05$ for both values of $\Gamma_{\rm loc}$.

\begin{figure}[!htb]
    \centering
    \includegraphics[width=\linewidth]{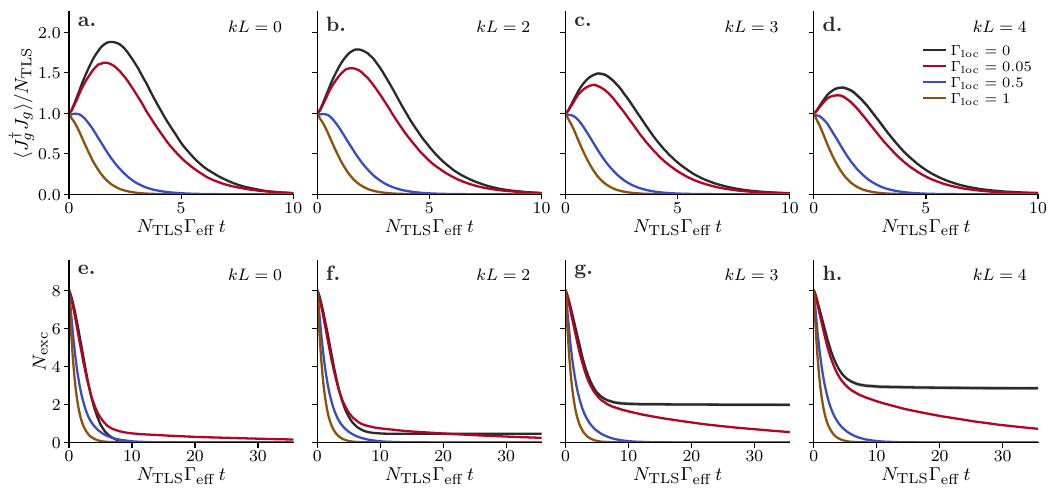}
    \caption{\textbf{Dependence on the local emission rate.} \textbf{a.}--\textbf{d.}~$\langle J_g^\dagger J_g\rangle/N_{\mathrm{TLS}}$ and \textbf{e.}--\textbf{h.}~$N_{\rm exc}$ for $kL=0$, $2$, $3$ and $4$, with $N_{\mathrm{TLS}}=8$, $\kappa=27$. Only MCWF simulation data is presented here.}
    \label{fig:local_emission_scan}
\end{figure}

Figure~\ref{fig:local_emission_scan} extends the comparison of collective emission and excitation number to stronger local emission. Already at $\Gamma_{\rm loc}=0.5$ the burst is gone for every spread: $\langle J_g^\dagger J_g\rangle/N_{\mathrm{TLS}}$ no longer rises above its initial value (its maximum after $t=0$ is $0.98$--$0.99$), and for $\Gamma_{\rm loc}=1.0$ it decreases monotonically. The dependence on $kL$ disappears with the burst: for $\Gamma_{\rm loc}\geq0.5$ the curves of the four spreads differ by less than $0.02$ at their maxima. The trapped excitation is then released on the local time scale, and $N_{\rm exc}<0.1$ at $N_{\mathrm{TLS}}\Gamma_{\rm eff}t=10$ for all spreads. For weak local emission, $\Gamma_{\rm loc}=0.05$, more excitation remains at intermediate times than without local emission for $kL=0$ and $2$ (for $kL=0$, $N_{\rm exc}=0.48$ instead of $0.01$ at $N_{\mathrm{TLS}}\Gamma_{\rm eff}t=10$). These results are for $N_{\mathrm{TLS}}=8$; since the collective rate grows with $N_{\mathrm{TLS}}$, we expect larger ensembles to keep the burst up to larger $\Gamma_{\rm loc}$.

\section{CNOT count of the binary-encoded qubit--qumode interaction}
\label{app:cnot-count}
In this appendix, we derive the CNOT count quoted in Section~\ref{sec:CV_DV_cost} for one emitter--mode term of Equation~(\ref{eq:H_sim}),
\begin{equation}
T=e^{i\varphi}\sigma^+a+e^{-i\varphi}\sigma^-a^\dagger ,
\label{eq:T_term}
\end{equation}
on a qubit-only device. A rotation of the emitter qubit about $z$ maps $\sigma^\pm\to e^{\pm i\varphi}\sigma^\pm$, so the phase costs no entangling gate and we set $\varphi=0$. The mode is stored in $q$ qubits in the binary representation as in Reference~\cite{vincent2026dynamics}, $\lvert n\rangle=\lvert b_{q-1}\cdots b_1b_0\rangle$ with $n=\sum_i b_i2^i$, and
\begin{equation}
a=\sum_{n=1}^{2^q-1}\sqrt{n}\,\lvert n-1\rangle\langle n\rvert ,
\end{equation}
which is the adjoint of the creation operator obtained from the recursion in Equation~(11) of Reference~\cite{vincent2026dynamics}. We use the single-qubit operators $\lvert0\rangle\langle1\rvert=(X+iY)/2$, $\lvert1\rangle\langle0\rvert=(X-iY)/2$ and $\lvert b\rangle\langle b\rvert=(I+(-1)^bZ)/2$.

Removing one photon means counting down by one in binary, and counting down always changes the bits in the same way: the lowest bit that is $1$ becomes $0$, every bit below it becomes $1$, and every bit above it is unchanged. If $n$ has exactly $k$ trailing zeros, i.e.\ $b_k=1$ and $b_i=0$ for $i<k$, then $n-1$ has $b_k=0$ and $b_i=1$ for $i<k$, and
\begin{equation}
\lvert n-1\rangle\langle n\rvert=\Big[\bigotimes_{i>k}\lvert b_i\rangle\langle b_i\rvert\Big]\otimes\lvert0\rangle\langle1\rvert_k\otimes\bigotimes_{i<k}\lvert1\rangle\langle0\rvert_i .
\end{equation}
We sort the terms of $a$ by the number $k+1$ of low bits they flip, $k=0,\dots,q-1$. Within one group the flipped bits are the same for every term, and only the untouched upper bits differ from term to term. Each group therefore separates into two parts,
\begin{equation}
a=\sum_{k=0}^{q-1}D_k\otimes L_k,\qquad
L_k=\lvert0\rangle\langle1\rvert_k\otimes\bigotimes_{i<k}\lvert1\rangle\langle0\rvert_i .
\end{equation}
The flip part $L_k$ acts on the $k+1$ lowest qubits and changes each of them. The weighting part $D_k=\sum_{b}\sqrt{n_k(b)}\bigotimes_{i>k}\lvert b_i\rangle\langle b_i\rvert$ acts on the $q-k-1$ upper qubits, which are not changed; it only reads their values to attach the strength $\sqrt{n}$, with $n_k(b)=2^k+\sum_{i>k}b_i2^i$. Since $D_k$ is real, diagonal and acts on different qubits from $L_k$, the emitter can be included in the flip part,
\begin{equation}
T=\sum_{k=0}^{q-1}D_k\otimes F_k,\qquad F_k=\sigma^+\otimes L_k+\sigma^-\otimes L_k^\dagger .
\label{eq:T_groups}
\end{equation}
In Pauli language, every qubit of the flip part $F_k$ carries $X$ or $Y$, and every upper qubit carries $I$ or $Z$.

The flip part is a product of $p=k+2$ single-qubit ladder operators $(X_i+is_iY_i)/2$, $s_i=\pm1$, on the emitter and the qubits $0,\dots,k$. Expanding,
\begin{equation}
\prod_{i=1}^{p}\frac{X_i+is_iY_i}{2}=\frac{1}{2^p}\sum_{R}i^{|R|}\Big(\prod_{i\in R}s_i\Big)X_{\bar R}Y_R ,
\end{equation}
where $R$ runs over the subsets of the $p$ qubits that carry $Y$ and $\bar R$ is its complement. Adding the reverse process, the Hermitian conjugate, replaces $i^{|R|}$ by $i^{|R|}+(-i)^{|R|}$, which vanishes for odd $|R|$ and equals $\pm2$ for even $|R|$. Emission and absorption together therefore cancel exactly half of the $X/Y$ patterns, and the patterns that remain have an even number of $Y$ operators: $F_k$ contains $2^{p-1}=2^{k+1}$ Pauli strings, each with $X$ or $Y$ on all $k+2$ qubits.

The weighting part is diagonal on the $q-k-1$ upper qubits and expands as $D_k=\sum_{S}d_SZ_S$ over the $2^{q-k-1}$ subsets $S$ of these qubits, with $Z_S=\prod_{i\in S}Z_i$. The strength $\sqrt{n}$ differs for each photon number, and for these weights none of the coefficients $d_S$ vanishes, which we checked explicitly for $q\le4$; every combination of $I$ and $Z$ on the upper qubits therefore appears.

The strings of group $k$ are every surviving flip pattern paired with every upper-qubit pattern. Strings from different groups cannot cancel, because they differ in where the $X$ and $Y$ operators stop: $k$ is the highest mode qubit that carries $X$ or $Y$. Every group contains the same number of strings, $2^{k+1}\cdot2^{q-k-1}=2^q$, and $T$ contains $q\,2^q$ strings in total.

A string of weight $w$ is exponentiated with $2(w-1)$ CNOT gates using a CNOT ladder and single-qubit basis changes~\cite{nielsen2010quantum}. In group $k$ a string has weight $w=k+2+|S|$, and summing $|S|$ over the $2^{q-k-1}$ subsets gives $(q-k-1)2^{q-k-2}$. The CNOT count of group $k$ is therefore
\begin{equation}
2\cdot2^{k+1}\Big[(k+1)\,2^{q-k-1}+(q-k-1)\,2^{q-k-2}\Big]=2^q\,(q+k+1),
\end{equation}
and summing over $k$,
\begin{equation}
N_{\rm CNOT}=2^q\sum_{k=0}^{q-1}(q+k+1)=2^q\Big[q(q+1)+\frac{q(q-1)}{2}\Big]=q\,(3q+1)\,2^{q-1}.
\label{eq:cnot_count}
\end{equation}
This gives $4$, $28$, $120$ and $416$ CNOT gates for $q=1,2,3,4$. For $q=1$, where $a=(X+iY)/2$ as in the single-qubit mapping of Reference~\cite{vincent2026dynamics}, it reduces to the two weight-two strings $XX$ and $YY$. For $q=2$ the strings are $XIX$, $XZX$, $YIY$, $YZY$ ($k=0$) and $XXX$, $XYY$, $YXY$, $YYX$ ($k=1$), with the emitter written first: two strings of weight two contribute $2$ CNOT gates each and six strings of weight three contribute $4$ each.

For the full Dicke model, the emitter carries $X$ instead of a ladder operator, so $F_k$ has $2^k$ strings and the count is halved, $q(3q+1)2^{q-2}$.  For $N_{\rm trunc}<2^q$ the matrix elements with $n\ge N_{\rm trunc}$ are set to zero, which can only remove strings, so Equation~(\ref{eq:cnot_count}) is an upper bound; for $N_{\rm trunc}=5$, $7$ and $9$ we find by explicit decomposition that it is reached. The count assumes all-to-all connectivity and compiles each string separately. Commuting strings such as $XIX$ and $YIY$ can share gates, so an optimized compilation can use fewer CNOT gates, while SWAP gates for restricted connectivity add more. The strings in $T$ do not all commute, so the product of their exponentials reproduces $e^{-iT\delta t}$ only up to an additional Trotter error, whereas the native Jaynes--Cummings gate implements it directly.

\section{Gate Decomposition of various terms in Equation~(\ref{eq:SF_Ham_main})}
\label{app_lmp_gate_decompose}
We wish to decompose the time-evolution operator \(U(t) = \exp(-iHt)\) in terms of CV-DV gates. To do this, we write the Hamiltonian as a sum of individual terms and employ the first-order Trotter approximation to separate \(U(t)\) into a product of unitary gates generated by each of these terms~\cite{nielsen2010quantum}. Define \(\delta t \equiv t / N_\mathrm{trot}\), where \(N_\mathrm{trot}\) denotes the number of Trotter steps, which must be chosen such that \(\delta t\) is small enough for the approximation to hold, that is, for the circuit decomposition to accurately reproduce the evolution of observables under \(U(t)\). The first-order Trotter approximation is expressed as

\begin{equation}
    U(t) = \exp\Big(-i \sum_j H_j t \Big)\approx \Big( \prod_j \exp(-iH_j \delta t) \Big)^{N_\mathrm{trot}}.
\end{equation}

Ideally, each operator \(\exp(-iH_j \delta t)\) in the Trotter decomposition will be expressible as a CV-DV gate or a product of CV-DV gates. All gates needed for a decomposition of \(U(t)\) involving the Hamiltonian defined in Equation~(\ref{eq:SF_Ham_main}) are given in Table~\ref{table:CV-DV_gates}; we will also need the Hadamard gate H and the phase gate S, which act on qubits:
\begin{equation}
    H = \frac{1}{\sqrt{2}}
    \begin{pmatrix}
        1 & 1 \\
        1 & -1
    \end{pmatrix};
\end{equation}
\begin{equation}
    S = 
    \begin{pmatrix}
        1 & 0 \\
        0 & i
    \end{pmatrix}.
\end{equation}
For more information about the properties and definitions of the gates in Table~\ref{table:CV-DV_gates}, see Section III of Reference~\cite{liu2026hybrid}; Table III.2 and Table III.3 are particularly useful summaries. 

{
\renewcommand{\arraystretch}{1.5}
\begin{center}
\begin{table}[h!]
\centering
\begin{tabular}{ |p{5cm}|p{7cm}| } 
 \hline
 \multicolumn{2}{|c|}{\textbf{Gates Used in Decomposition}} \\ 
 \hline
 Qubit \(z\)-Rotation & \( \mathrm{r}_z (\theta) = \exp(-i \frac{\theta}{2} Z) \) \\ 
 \hline
 Controlled-Not & \(\mathrm{CX} = \ket{0} \bra{0} \otimes I + \ket{1} \bra{1} \otimes X\) \\
 \hline
 Qumode Phase-Space Rotation & \( \mathrm{R}(\theta) = \exp(-i\theta b^{\dagger}b) \) \\ 
 \hline
 Conditional Rotation & \( \mathrm{CR}(\theta) = \exp(-i \frac{\theta}{2} Z b^{\dagger}b) \) \\
 \hline
 Qumode Displacement & \( \mathrm{D}(\alpha) = \exp(\alpha b^{\dagger} - \alpha^{*}b) \) \\ 
 \hline
 Conditional Displacement & \( \mathrm{CD}(\alpha) = \exp\big( Z(\alpha b^{\dagger} - \alpha^{*}b) \big) \) \\
 \hline
 Qumode Squeezing & \( \mathrm{S}(\zeta) = \exp\big( \frac{1}{2}(\zeta^{*}b^2 - \zeta b^{\dagger \,2} ) \big) \) \\
 \hline
 Conditional Squeezing & \( \mathrm{CS}(\zeta) = \exp\big( \frac{1}{2} Z(\zeta^{*}b^2 - \zeta b^{\dagger \,2}) \big) \) \\
 \hline
 Jaynes--Cummings & \( \mathrm{JC}(\theta, \varphi) = \exp\big( -i \theta (e^{i\varphi} \sigma^- a^\dagger + e^{-i\varphi} \sigma^+ a) \big) \) \\
 \hline
\end{tabular}
\caption{\justifying{List of all CV-DV gates necessary to simulate the superfluorescence Hamiltonian, using the conventions in Reference~\cite{liu2026hybrid}. \(I\) denotes the \(2\times2\) identity matrix, \(X,Y,Z\) denote the Pauli matrices, and \(a, a^\dagger, b, b^\dagger\) denote the annihilation and creation operators for the photon and phonon modes, respectively.} }
\label{table:CV-DV_gates}
\end{table}
\end{center}
}

\subsection{Noninteracting Terms}

The first term \(H_\mathrm{ex}\) represents the free exciton Hamiltonian: 

\begin{equation}
    H_\mathrm{ex} = \sum_{n=1}^{N_\mathrm{TLS}} \omega_n \sigma_n^{+} \sigma_n^{-}.
\end{equation}
This term involves the exciton deexcitation and excitation operators \(\sigma_n^-\) and \(\sigma_n^+\) acting on qubit \(n\). Using the convention $\ket{e}=\ket{0}$, $\ket{g}=\ket{1}$, these are

\begin{equation}
    \sigma_n^\pm = I \otimes...\otimes \, \sigma^\pm \, \otimes ... \otimes I, 
\end{equation}

\begin{equation}
    \sigma^- = \ket{g}\bra{e} = 
    \begin{pmatrix}
        0 \\
        1
    \end{pmatrix}
    \begin{pmatrix}
        1 & 0
    \end{pmatrix} = 
    \begin{pmatrix}
        0 & 0 \\
        1 & 0
    \end{pmatrix},
\end{equation}

\begin{equation}
    \sigma^+ = \ket{e}\bra{g} = 
    \begin{pmatrix}
        1 \\
        0
    \end{pmatrix}
    \begin{pmatrix}
        0 & 1
    \end{pmatrix} = 
    \begin{pmatrix}
        0 & 1 \\
        0 & 0
    \end{pmatrix}.
\end{equation}
Using the preceding definitions we can express \(\sigma^+ \sigma^-\) in terms of Pauli operators: 

\begin{equation}
    \sigma^+ \sigma^- = 
    \begin{pmatrix}
        0 & 1 \\
        0 & 0
    \end{pmatrix}
    \begin{pmatrix}
        0 & 0 \\
        1 & 0
    \end{pmatrix} = 
    \begin{pmatrix}
        1 & 0 \\
        0 & 0
    \end{pmatrix} = 
    \frac{I+Z}{2}.
\end{equation}
The free exciton term is then given by

\begin{equation}
    H_{\mathrm{ex}} = \sum_{n=1}^{N_\mathrm{TLS}} \frac{\omega_n}{2} \big( I_n + Z_n \big),
\end{equation}
so after exponentiation we arrive at the circuit decomposition 

\begin{equation}
    U_\mathrm{ex}(t) = \exp\bigg(-i\sum_{n=1}^{N_\mathrm{TLS}} \frac{\omega_n}{2} \big( I_n + Z_n \big) t\bigg) = 
    \prod_{n=1}^{N_\mathrm{TLS}} e^{-i \frac{\omega_n}{2} t} \mathrm{r}_z(\omega_n t)_n.
\end{equation}
Note that this decomposition is exact as all terms in the sum commute. 

The free phonon and photon terms of the Hamiltonian are given by 

\begin{align}
    H_{\mathrm{phon}} &= \sum_{\bm{k}} \omega_{\bm{k}}
    b_{\bm{k}}^{\dagger} b_{\bm{k}}
    \stackrel{\bm{k}=\bm{0}}{=}
    \omega_{\bm{0}} b^{\dagger}b, \\
    H_{\mathrm{phot}} &= \sum_{\bm{q}} \omega_{\bm{q}}
    a_{\bm{q}}^{\dagger}a_{\bm{q}}.
\end{align}
The corresponding time-evolution operators are then given by phase-space rotations acting on each qumode:

\begin{align}
    U_{\mathrm{phon}}(t) &= \exp(-i\omega_{\bm{0}}b^\dagger bt)
    = \mathrm{R}(\omega_{\bm{0}}t), \\
    U_{\mathrm{phot}}(t) &= \exp\left(-i\sum_{\bm{q}}
    \omega_{\bm{q}}a_{\bm{q}}^\dagger a_{\bm{q}}t\right)
    = \prod_{\bm{q}}\mathrm{R}(\omega_{\bm{q}}t).
\end{align}

These decompositions are also exact, as all terms in the summation commute.

\subsection{First-Order Exciton-Phonon Interaction}

\begin{figure}
    \centering
    \includegraphics[width=0.6\linewidth]{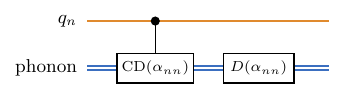}
    \caption{\justifying{Gate construction of the first order exciton-phonon term when $m=n$ in Equation~(\ref{fig_exciton_phonon_first_order}), with $\alpha_{nn}=-i g_{nn}^{(1)*}t/2$.}}
    \label{fig:Figures_3}
\end{figure}

The first-order exciton-phonon interaction term is given by

\begin{equation}
    H_{\mathrm{ex-phon}}^{(1)} 
    = \sum_{m=1}^{N_\mathrm{TLS}} \sum_{n=1}^{N_\mathrm{TLS}} \sigma_m^{+} \sigma_n^{-} \Big( g_{mn}^{(1)} b + g_{mn}^{(1)*} b^{\dagger} \Big).
\end{equation}
Note that since there is a double summation, the representation of \(\sigma_m^+ \sigma_n^-\) in terms of Pauli operators will be different for cases \(m = n\) and \(m \neq n\). Separating the equation into \(m = n\) and \(m \neq n\) portions yields

\begin{align}
    H_{\mathrm{ex-phon}}^{(1)} &= \sum_{n=1}^{N_\mathrm{TLS}} \sigma_n^{+} \sigma_n^{-} \Big( g_{nn}^{(1)} b + g_{nn}^{(1)*} b^{\dagger} \Big)
    + \sum_{m \neq n}^{N_\mathrm{TLS}} \sigma_m^{+} \sigma_n^{-} \Big( g_{mn}^{(1)} b + g_{mn}^{(1)*} b^{\dagger} \Big) \\
    &\stackrel{g_{nm}^{(1)} = g_{mn}^{(1)}}{=} \sum_{n=1}^{N_\mathrm{TLS}} \sigma_n^{+} \sigma_n^{-} \Big( g_{nn}^{(1)} b + g_{nn}^{(1)*} b^{\dagger} \Big)
    +  \sum_{m < n}^{N_\mathrm{TLS}} \Big ( \sigma_m^{+} \sigma_n^{-} + \sigma_m^{-} \sigma_n^{+} \Big) \Big( g_{mn}^{(1)} b + g_{mn}^{(1)*} b^{\dagger} \Big).
\end{align}
The Pauli representation of \(\sigma_m^+ \sigma_n^-\) in the \(m = n\) case will be the same as it was for the free exciton term, so we have 

\begin{equation}
    H_{\mathrm{ex-phon}}^{(1) \, m=n} = \sum_{n=1}^{N_\mathrm{TLS}} \frac{I_n}{2} \Big( g_{nn}^{(1)} b + g_{nn}^{(1)*} b^{\dagger} \Big) + \sum_{n=1}^{N_\mathrm{TLS}} \frac{Z_n}{2} \Big( g_{nn}^{(1)} b + g_{nn}^{(1)*} b^{\dagger} \Big).
\end{equation}
Each term in the first half of the equation generates a qumode displacement gate after exponentiation: 
\begin{equation}
     \exp\bigg( -\frac{i}{2} \Big( g_{nn}^{(1)} b + g_{nn}^{(1)*} b^{\dagger} \Big) t \bigg) = \exp\bigg( \Big( -i\frac{g_{nn}^{(1)*} t}{2} \Big) b^\dagger - \Big( -i\frac{g_{nn}^{(1)*} t}{2} \Big)^* b \bigg) 
     = \mathrm{D}\bigg(\!\!-i\frac{g_{nn}^{(1)*} t}{2}\bigg).
\end{equation}
The only difference between the first half and the second half of \(H_{\mathrm{ex-phon}}^{(1) \, m=n}\) is the presence of \(Z_n\), which generates a conditional displacement rather than a displacement. The decomposition for one term of the \(m = n\) case is therefore 
\begin{equation}
    U_{\mathrm{ex-phon}}^{(1) \, nn} (t) = 
    \mathrm{D}\bigg(\!\!-i\frac{g_{nn}^{(1)*} t}{2}\bigg) \mathrm{CD}\bigg(\!\!-i\frac{g_{nn}^{(1)*} t}{2}\bigg), \label{fig_exciton_phonon_first_order}
\end{equation}
which is exact since all terms in the \(m = n\) sum commute. The circuit diagram for the \(m = n\) terms is shown in Figure~\ref{fig:Figures_3}. 

\begin{figure*}
    \centering
\includegraphics[width=\linewidth]{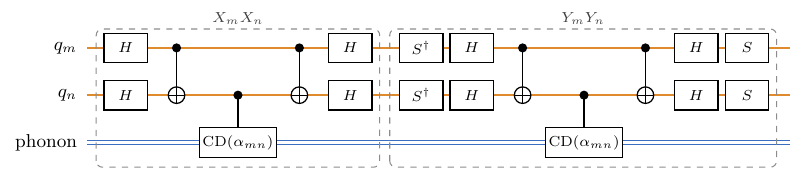}
    \caption{\justifying{Gate construction of the first order exciton-phonon term when $m\neq n$, Equation~(\ref{ex-phon-1_decomp}), with $\alpha_{mn}=-i g_{mn}^{(1)*}\delta t/2$.}}
    \label{fig:ex-phon-1-circuit-mneqn}
\end{figure*}

To treat the \(m \neq n\) case, first note that 
\begin{equation}
    \sigma^\pm = \frac{X \pm iY}{2} \implies
\end{equation}
\begin{align}
    \sigma_m^{+} \sigma_n^{-} + \sigma_m^{-} \sigma_n^{+}
    &= \frac{1}{4} \Big[ \big( X_m + iY_m \big) \big( X_n - iY_n \big) + \big( X_m - iY_m \big) \big( X_n + iY_n \big) \Big] \\
    &= \frac{1}{2} \big( X_m X_n + Y_m Y_n \big).
\end{align} 
Thus

\begin{equation}
    H_{\mathrm{ex-phon}}^{(1) \, m \neq n} = 
    \frac{1}{2} \sum_{m < n}^{N_\mathrm{TLS}} X_m X_n \Big( g_{mn}^{(1)} b + g_{mn}^{(1)*} b^{\dagger} \Big) + \frac{1}{2} \sum_{m < n}^{N_\mathrm{TLS}} Y_m Y_n \Big( g_{mn}^{(1)} b + g_{mn}^{(1)*} b^{\dagger} \Big).
\end{equation}
To handle the terms in the preceding equation, it is helpful to define a gate not listed in Table~\ref{table:CV-DV_gates}, CCD, which is a qumode displacement conditioned on \textit{two} qubits, as opposed to just one as with CD: 
\begin{equation}
\mathrm{CCD}(\alpha) \equiv \exp \big( Z_m Z_n (\alpha b^{\dagger} - \alpha^{*}b) \big).
\end{equation}
Consider the four two-qubit computational basis states \( \big \{ \ket{00}, \ket{01}, \ket{10}, \ket{11} \big \} \). \(\mathrm{CCD}(\alpha)\) performs a qumode displacement of \(+\alpha\) if the qubits are in the same state, and one of \(-\alpha\) if the qubits are in different states. This gate can be decomposed into CV-DV gates: 
\begin{equation}
\mathrm{CCD}(\alpha) = \mathrm{CX}_{mn} \mathrm{CD}_n (\alpha) \mathrm{CX}_{mn},
\end{equation}
where \(\mathrm{CX}_{mn}\) denotes a 2-qubit CNOT with control qubit \(m\) and target qubit \(n\), and \(\mathrm{CD}_n\) indicates that the controlled displacement uses qubit \(n\) as the control. It is straightforward to verify that this gate acts on the basis states in the same way as CCD(\(\alpha\)), so the two expressions are equivalent. To handle expressions such as CCD with the \(Z\) operators replaced with \(X\) or \(Y\), it is necessary to perform the appropriate transformation in each case: 
\begin{equation}
HZH = X \implies \exp \big( X_m X_n (\alpha b^{\dagger} - \alpha^{*}b) \big) = (H_m H_n)\mathrm{CCD}(\alpha)(H_m H_n);
\end{equation}
\begin{equation}
(SH)Z(SH)^\dagger = Y \implies\exp \big( Y_m Y_n (\alpha b^{\dagger} - \alpha^{*}b) \big) = (SH)_m (SH)_n \mathrm{CCD}(\alpha)(SH)_m^\dagger (SH)_n^\dagger.
\end{equation}
Hence the decompositions of the two terms of the \(m < n\) sum for one Trotter step are 
\begin{equation}
U_{\mathrm{ex-phon}}^{(1) \, XX, \, mn} (\delta t) \approx (H_m H_n)\mathrm{CX}_{mn} \mathrm{CD}_n \bigg(-\frac{i}{2} g_{mn}^{(1)*} \delta t \bigg) \mathrm{CX}_{mn}(H_m H_n)
\end{equation}
and
\begin{equation}
U_{\mathrm{ex-phon}}^{(1) \, YY, \, mn} (\delta t) \approx (SH)_m (SH)_n \mathrm{CX}_{mn} \mathrm{CD}_n \bigg(-\frac{i}{2} g_{mn}^{(1)*} \delta t \bigg) \mathrm{CX}_{mn} (SH)_m^\dagger (SH)_n^\dagger.
\end{equation}
The circuit diagram for the \(m \neq n\) terms is shown in Figure~\ref{fig:ex-phon-1-circuit-mneqn}. We now have the circuit decomposition for the first-order exciton-phonon interaction terms for one Trotter step, given by 

\begin{equation}\label{ex-phon-1_decomp}
    U_{\mathrm{ex-phon}}^{(1)} (\delta t) \approx 
    \prod_{m < n}^{N_\mathrm{TLS}} \bigg( U_{\mathrm{ex-phon}}^{(1) \, \, YY, \, mn} (\delta t) U_{\mathrm{ex-phon}}^{(1) \, \, XX, \, mn} (\delta t) \bigg) 
    \prod_{n = 1}^{N_\mathrm{TLS}} \bigg( U_{\mathrm{ex-phon}}^{(1) \, nn} (\delta t) \bigg).
\end{equation}
The gate sequence written in equation \ref{ex-phon-1_decomp} is not exact since not all terms in this part of the Hamiltonian commute. 

\subsection{Second-Order Exciton-Phonon Interaction}

The second-order exciton-phonon interaction term is given by

\begin{align}
H_{\mathrm{ex-phon}}^{(2)} &= \sum_{n=1}^{N_\mathrm{TLS}} \sigma_n^{+} \sigma_n^{-} \big(g_n^{(2)} b + g_n^{(2)*} b^{\dagger}\big)^2 \\ &= \sum_{n=1}^{N_\mathrm{TLS}} \bigg( \sigma_n^{+} \sigma_n^{-} \Big( \big( g_n^{(2)} \big)^2 b^2 + \big( g_n^{(2)*} \big)^2 b^{\dagger \, 2} \Big) + \sigma_n^{+} \sigma_n^{-} \Big( 2 \big| g_n^{(2)} \big|^2 b^{\dagger} b \Big) + \sigma_n^{+} \sigma_n^{-} \big| g_n^{(2)} \big|^2 \bigg),
\end{align}
where in the second line we have used the commutation relation \([b,b^\dagger] = 1\) to normal order all creation and annihilation operators, that is, we have placed all \(b^\dagger\) operators to the left of all \(b\) operators. To understand why this is necessary, see Section II.C of Reference~\cite{liu2026hybrid}. 

\begin{figure}
    \centering
\includegraphics[width=0.8\linewidth]{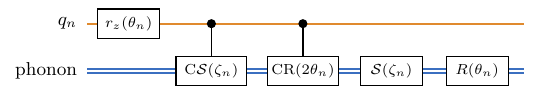}
    \caption{\justifying{Circuit diagram for the second-order exciton-phonon interaction term, Equation~(\ref{ex-phon-2_decomp}), with $\zeta_n=i(g_n^{(2)*})^2\delta t$ and $\theta_n=|g_n^{(2)}|^2\delta t$.}}
    \label{fig:second_ord_ex}
\end{figure}

There are three groups of operators under the summation. The first group includes second powers of creation and annihilation operators. This group will generate a (squeezing, conditional squeezing) pair of gates due to the \(\sigma^+ \sigma^-\) factor. This is for the same reason that the (displacement, conditional displacement) pair was generated in the \(m=n\) case of the first-order decomposition. The second group involves first powers of creation and annihilation operators and will generate a (rotation, conditional rotation) pair of operators. The third group only includes \(\sigma^+ \sigma^-\), so its decomposition is equivalent to that of the free exciton term (a qubit z rotation with a phase factor). The circuit decompositions of the \(n\)th term of the first, second, and third groups are then given by

\begin{equation}
U_{\mathrm{ex-phon}}^{(2) \, \mathrm{S}, \, n} (\delta t) = 
\mathrm{S}\Big( i\big( g_n^{(2)*} \big)^2 \delta t \Big) \mathrm{CS}\Big( i\big( g_n^{(2)*} \big)^2 \delta t \Big),
\end{equation}

\begin{equation}
U_{\mathrm{ex-phon}}^{(2) \, \mathrm{R}, \, n} (\delta t) = 
\mathrm{R}\Big( \big| g_n^{(2)} \big|^2 \delta t \Big) \mathrm{CR}\Big( 2\big| g_n^{(2)} \big|^2 \delta t \Big),
\end{equation}

\begin{equation}
U_{\mathrm{ex-phon}}^{(2) \, \mathrm{r}, \, n} (\delta t) = 
e^{-i \frac{\big| g_n^{(2)} \big|^2}{2} \delta t} \; \mathrm{r}_z\Big( \big | g_n^{(2)} \big |^2 \delta t \Big)_n,
\end{equation}
so the circuit decomposition for the second-order exciton-phonon interaction terms for one Trotter step is given by 

\begin{equation}\label{ex-phon-2_decomp}
    U_{\mathrm{ex-phon}}^{(2)}(\delta t) = \prod_{n = 1}^{N_\mathrm{TLS}} \bigg( U_{\mathrm{ex-phon}}^{(2) \, \mathrm{r}, \, n} (\delta t) U_{\mathrm{ex-phon}}^{(2) \, \mathrm{R}, \, n} (\delta t) U_{\mathrm{ex-phon}}^{(2) \, \mathrm{S}, \, n} (\delta t) \bigg).
\end{equation}
The circuit diagram for the second-order exciton--phonon interaction terms is shown in Figure~\ref{fig:second_ord_ex}.

\end{document}